\documentclass[11pt,a4paper]{article}

\usepackage[utf8]{inputenc}
\usepackage[T1]{fontenc}
\usepackage{lmodern}
\usepackage[margin=2.5cm]{geometry}
\usepackage{amsmath,amssymb,amsthm}
\usepackage{bm}
\usepackage{graphicx}
\usepackage{tikz}
\usetikzlibrary{arrows.meta,decorations.pathreplacing,patterns,calc}
\usepackage{pgfplots}
\pgfplotsset{compat=1.17}
\usepackage[font=small,labelfont=bf]{caption}
\usepackage{subcaption}
\usepackage[colorlinks=true,linkcolor=blue!50!black,citecolor=blue!50!black,urlcolor=blue!50!black]{hyperref}
\usepackage{microtype}

\renewcommand{\thesection}{\Roman{section}}

\makeatletter\renewcommand{\p@subsection}{\thesection\,}\makeatother

\newtheoremstyle{axiomstyle}{6pt}{6pt}{\itshape}{}{\bfseries}{.}{0.5em}{}
\theoremstyle{axiomstyle}
\newtheorem{axiom}{Axiom}
\theoremstyle{remark}
\newtheorem*{remark}{Remark}

\newcommand{\dd}{\mathrm{d}}
\newcommand{\bra}[1]{\langle #1|}
\newcommand{\ket}[1]{|#1\rangle}
\newcommand{\braket}[2]{\langle #1|#2\rangle}
\newcommand{\avg}[1]{\langle #1\rangle}

\title{\textbf{Reducing All Measurements in Quantum Mechanics\\ to Position Measurements}}
\author{Georgi K. Kostadinov and Lachezar S. Simeonov\\[2pt]
\small\itshape Department of Physics, Sofia University, James Bourchier 5 blvd, 1164 Sofia, Bulgaria}
\date{\small November 2026}

\begin{document}
\maketitle

\begin{abstract}
\noindent
Following a suggestion of Bell, we show how measurements of momentum, energy, spin and orbital angular momentum in non-relativistic quantum mechanics can all be reduced to measurements of position. We assume only two things: the Schr\"odinger equation, and Born's rule for position. We do not assume any particular interpretation, so the work is fully consistent with the standard (Copenhagen) interpretation, or any other interpretation consistent with Born's rule, say Bohmian mechanics. The other observables are then given \emph{operational definitions} through simple thought (Gedanken) experiments. We use time-of-flight experiments for momentum and energy, an adiabatic time-of-flight experiment for the energy of bound states, and Stern--Gerlach experiments for spin and orbital angular momentum. From these definitions we \emph{derive}, rather than postulate, the familiar rules of quantum mechanics: the operators $-i\hbar\nabla$, $\hat H$, $\tfrac{\hbar}{2}\sigma_z$ and $-i\hbar\,\mathbf r\times\nabla$, their eigenvalues, and the rule that the squared modulus of an expansion coefficient gives a probability. We also derive the rule that a system in an eigenstate of an operator has a definite value of the corresponding quantity, equal to the eigenvalue. In our experiments this simply means that every run gives the same result. For the energy we give a derivation based on Green's functions and the method of stationary phase, which we have not found in the literature. One possible reading of this work is that it offers alternative postulates for standard quantum mechanics, which we hope are more intuitive and more natural. Another reading is that it makes visible the operational definitions that stand behind the standard postulates. A third reading is that it shows which of the standard axioms are experimental facts and which are operational definitions. In this light a ``measurement'' is better called an \emph{experiment}: an interaction between system and apparatus that produces a value, rather than a procedure that reveals a value the system already had. We explain how this makes contextuality natural, comment on the Kochen--Specker theorem, and suggest that contextuality need not be read as a dependence of reality itself on the context. Our thought experiments are only one possible choice; the same method allows many other scenarios, \emph{pro suo ingenio}.
\end{abstract}

\tableofcontents

\section{Introduction}

\subsection*{The problem}

In the standard textbook presentation of quantum mechanics, every observable is represented by a Hermitian operator. The possible results of a measurement are the eigenvalues of that operator, and the probability of each result is the squared modulus of the projection of the state onto the corresponding eigenvector. These rules are usually stated as postulates~\cite{Dirac,vonNeumann,LandauQM}. They work extremely well, but for a student they often look unmotivated. Why should momentum be $-i\hbar\,\partial/\partial x$? Why should the probability of an energy be $|\braket{\Phi_n}{\Psi}|^2$? And why should the same rule, ``project and square,'' hold for every observable at once?

Historically, the rules came in two steps. Born first proposed the probabilistic meaning of the wave function in his study of collisions~\cite{Born1926}. In a collision experiment what is recorded is where the scattered particle ends up, so Born's rule began as a rule for positions. The general rule for an arbitrary observable was formulated later, in the abstract language of Hilbert spaces, by Dirac and von Neumann~\cite{Dirac,vonNeumann}. In that general form the connection with what is actually seen in the laboratory is no longer visible.

\subsection*{Bell's remark}

Bell made a simple observation about this~\cite{Bell,BellAgainst}. In practice, every measurement ends with a position: the position of a pointer, of a spot on a screen, of a track in a detector. If this is so, then position is the only quantity we really need to postulate rules for. All other ``observables'' should be defined by the experiments we use to measure them, and their rules should follow from the theory of position measurements. Bell went further and suggested that the very word ``measurement'' is misleading, since in most cases nothing is simply read off: the system interacts with an apparatus, and the result is produced by the whole experiment~\cite{BellAgainst}.

The idea that a physical quantity is defined by the operations used to measure it is older. In general physics it is known as operationalism, and it was formulated by Bridgman~\cite{Bridgman}. It also guided the founders of quantum mechanics: Heisenberg built his matrix mechanics on ``observable quantities'' only~\cite{Heisenberg1925}. Bell's remark gives this old idea a sharp and economical form: one probability rule, for position, should be enough.

\subsection*{Earlier work}

Parts of this programme have been carried out before, and we wish to acknowledge them.

For \emph{momentum}, the connection with position is old. Kemble showed in 1937 that a freely moving wave packet, after a long time, takes the shape of its own momentum distribution, with position and momentum connected by the classical relation $p=mx/t$~\cite{Kemble}. This result, now called the \emph{imaging theorem}, has been generalized and applied to collision experiments by Briggs and Feagin~\cite{BriggsFeagin}. Bohm discussed time-of-flight measurements of momentum in his 1952 papers~\cite{Bohm,Bohm2}, and a time-of-flight derivation of the momentum operator can also be found in the book of Feynman and Hibbs~\cite{FeynmanHibbs}.

For the \emph{energy} of a particle that escapes to infinity, a close mathematical relative exists in rigorous scattering theory. Dollard's scattering-into-cones theorem~\cite{Dollard} states that, at late times, the probability to find the particle in a cone equals the probability that its outgoing momentum lies in the same cone. Later work introduced the asymptotic velocity, the limit of $\mathbf x/t$ at late times, as a self-adjoint operator that commutes with the Hamiltonian~\cite{DerezinskiGerard}. Taken together, these results imply that the late-time distribution of $\tfrac12 m(\mathbf x/t)^2$ coincides with the energy distribution of the scattering part of the state. In scattering theory, however, this is a technical result about the behaviour of states at late times, used mainly to prove asymptotic completeness. It is not used to \emph{define} energy, nor to derive the energy postulate. What is new here is the use of this late-time position as the operational definition of energy, and an elementary derivation, based on Green's functions and the method of stationary phase, of the energy postulate from that definition.

The general idea, that operators arise as compact summaries of experiments whose results are read off from final positions, was developed systematically by D\"urr, Goldstein and Zangh\`i~\cite{DGZ} (see also the books~\cite{Holland,DurrTeufel}). Their analysis is carried out within Bohmian mechanics, where the particles have definite positions at all times and are distributed according to $|\Psi|^2$. Our work goes beyond this: we do not assume Bohmian mechanics, so our derivations hold in any interpretation of quantum mechanics that is consistent with Born's rule, while their analysis is framed within Bohmian mechanics. Nikoli\'c has argued that it is sufficient to postulate the Born rule only for positions, since its general form can then be derived~\cite{Nikolic}. In Caticha's entropic dynamics, too, position is taken as the only directly observed quantity~\cite{Caticha}. A more general, operational formulation of quantum measurements, in terms of positive operator-valued measures, is presented in Ref.~\cite{BLM}.

Two further lines of work are close to ours. First, the time at which a particle arrives at a detector has been studied in great detail; see the review of Muga and Leavens~\cite{MugaLeavens}. In Sec.~\ref{sec:energy} we define the energy by the position of the particle at a fixed late time, and we show that recording the arrival time at a fixed detector instead gives the same result. Second, the Stern--Gerlach experiment has been analysed many times within standard quantum mechanics, by following the wave packet through the inhomogeneous field; see, for example, Ref.~\cite{Platt}. We use the same kind of analysis in Sec.~\ref{sec:spin}, but with a different aim: to \emph{define} spin and angular momentum by the position on the screen, and to \emph{derive} their operators from it.

\subsection*{What this paper does}

In this paper we carry out Bell's programme explicitly, and in one place, for four quantities: momentum, energy, spin and orbital angular momentum. We assume only:
\begin{itemize}
\item the Schr\"odinger equation, and
\item Born's rule for position: the probability density to find the particle at $\mathbf r$ is $|\Psi(\mathbf r,t)|^2$.
\end{itemize}
(The Schr\"odinger equation itself can be motivated from the Hamilton--Jacobi and eikonal equations~\cite{Simeonov}; here we simply take it as given.)
For every other quantity we describe a thought experiment that ends with a position measurement. We then \emph{define} the quantity by a formula that turns the measured position (and the measured time) into a number. From these definitions we derive the operator, the eigenvalues and the probability rule for each quantity.

We stress from the start that we do \emph{not} assume any particular interpretation of quantum mechanics. Apart from the Schr\"odinger equation, the only physical input is Born's rule for position. There are no hidden variables, no particle trajectories, and no assumption about what happens ``during'' a measurement. Our work is therefore fully consistent with the standard, Copenhagen interpretation, and every step can be followed by a reader who holds it. It is equally consistent with other interpretations. For instance, it fits naturally with Bohmian mechanics~\cite{Bohm,DGZ}, in which the particle always has a definite position and the other ``observables'' are understood as summaries of particular experiments~\cite{DGZ}. But nothing in our derivations depends on that view. We return to this point in Sec.~\ref{sec:discussion}.

Momentum is included mainly for completeness and as a warm-up; the results of that section are well known~\cite{Kemble,FeynmanHibbs,DGZ}. To our knowledge, the following parts are new:
\begin{itemize}
\item the operational definition of energy for the continuous spectrum by the position of the escaping particle at a late time, and the derivation from it of the energy rule $|\braket{E,\sigma}{\Psi}|^2$, for an arbitrary potential, using Green's functions and the method of stationary phase (Sec.~\ref{sec:energy-scatt}). The underlying mathematical relation is implicit in rigorous scattering theory~\cite{Dollard,DerezinskiGerard}, but there it is not used to define energy or to derive its postulate;
\item the derivation of the energy rules for bound states from a slow (adiabatic) release of the particle, one level at a time, followed by a time-of-flight measurement (Sec.~\ref{sec:energy-bound}). Here a single additional axiom, motivated by classical statistical physics, is enough. A similar slow release is used in practice: in the ``selective field ionization'' of Rydberg atoms~\cite{Gallagher}, and in the ``band mapping'' of cold atoms in optical lattices, where the lattice is switched off slowly and the band populations are then read off from a time-of-flight image~\cite{Sander,BlochRMP}. The protective measurements of Aharonov, Anandan and Vaidman~\cite{AAV} also use slow interactions with energy eigenstates, but with a different aim: to measure the mean value of an observable without disturbing the state, not to define the energy;
\item the derivation of the operator $-i\hbar\,\partial/\partial\varphi$ of orbital angular momentum, and of its integer eigenvalues, from the position of an atom on the screen of a Stern--Gerlach apparatus (Sec.~\ref{sec:orbital}).
\end{itemize}
Taken together, these results show that all the familiar observables of non-relativistic quantum mechanics can be reduced to position measurements within standard quantum mechanics, without any interpretation-specific assumption.

The plan is as follows. In Sec.~\ref{sec:momentum} we define momentum through a time-of-flight (TOF) experiment, and derive its probability density and its operator. In Sec.~\ref{sec:energy} we define energy, first for particles that fly away to infinity (Sec.~\ref{sec:energy-scatt}), and then for particles in bound states (Sec.~\ref{sec:energy-bound}). For the first case we use Green's functions and the method of stationary phase. For the second case we use a slow (adiabatic) change of the potential that lets the particle escape one level at a time, and then measure its energy by its time of flight. In Sec.~\ref{sec:spin} we define spin and orbital angular momentum through Stern--Gerlach experiments. In Sec.~\ref{sec:discussion} we discuss what these derivations tell us about measurement and contextuality.

The paper is written so that it can be read by students who have taken a first course in quantum mechanics. For this reason we give all intermediate steps.

\section{Momentum}\label{sec:momentum}

In this section we give an operational definition of momentum, using a time-of-flight (TOF) Gedanken experiment. We then derive the familiar rules for momentum: its probability density, its operator, and its eigenstates.

\subsection{Assumptions and definition}

For simplicity we consider motion along one axis, the $x$ axis. The extension to three dimensions is straightforward and is given at the end of the section.

\begin{axiom}[Schr\"odinger equation and Born's rule for position]\label{ax:born}
A single particle obeys the Schr\"odinger equation
\begin{equation}\label{eq:schr}
i\hbar\,\frac{\partial\Psi}{\partial t}=-\frac{\hbar^2}{2m}\frac{\partial^2\Psi}{\partial x^2}+U(x)\Psi .
\end{equation}
The probability density to find the particle at position $x$ is $\rho(x,t)=|\Psi(x,t)|^2$.
\end{axiom}
We assume Born's rule for position, and \emph{only} for position. Momentum will now be defined by an experiment.

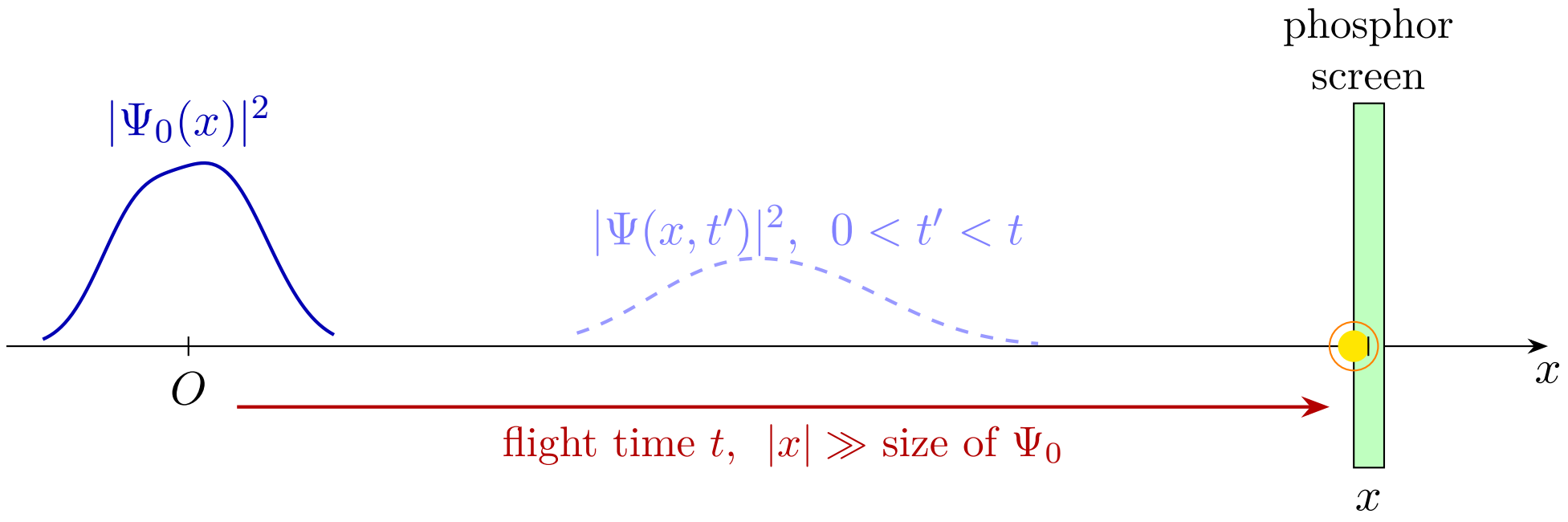
\begin{figure}[t]
\centering
\begin{tikzpicture}[scale=1.0,>=Stealth]
  \draw[->] (-1.5,0) -- (11.2,0) node[below] {$x$};
  \draw[thick,blue!70!black,domain=-1.2:1.2,samples=80]
     plot (\x,{1.4*exp(-3*(\x-0.25)^2)+0.9*exp(-5*(\x+0.45)^2)});
  \node[blue!70!black] at (0,1.85) {$|\Psi_0(x)|^2$};
  \draw (0,0.08) -- (0,-0.08) node[below] {$O$};
  \draw[thick,blue!40,dashed,domain=3.2:7.0,samples=80]
     plot (\x,{0.55*exp(-0.9*(\x-5.1)^2)+0.35*exp(-1.4*(\x-4.2)^2)});
  \node[blue!50] at (5.1,0.95) {$|\Psi(x,t')|^2$, \ $0<t'<t$};
  \fill[green!25] (9.6,-1.0) rectangle (9.85,2.0);
  \draw (9.6,-1.0) rectangle (9.85,2.0);
  \node[align=center,font=\small] at (9.72,2.45) {phosphor\\ screen};
  \fill[yellow!90!orange] (9.6,0) circle (0.13);
  \draw[orange] (9.6,0) circle (0.2);
  \draw (9.72,0.08) -- (9.72,-0.08);
  \node[below] at (9.72,-1.05) {$x$};
  \draw[->,thick,red!70!black] (0.4,-0.5) -- node[below,font=\small]{flight time $t$, \ $|x|\gg$ size of $\Psi_0$} (9.4,-0.5);
\end{tikzpicture}
\caption{Time-of-flight (TOF) Gedanken experiment for momentum. At $t=0$ the particle is in the state $\Psi_0$, localized near the origin $O$; any confining potential is switched off at this moment. The particle flies freely. After a long time $t$ it is detected on a screen at position $x$. The momentum is \emph{defined} as $p_x=mx/t$.}
\label{fig:tof-momentum}
\end{figure}

The TOF experiment is shown in Fig.~\ref{fig:tof-momentum}. The particle is initially in a state $\Psi_0$ centred at the origin $O$. This may be a localized wave packet, or a state in some potential well. At $t=0$ we switch off the potential (if there is one), and wait for a time $t$. Then we measure the position of the particle, for instance with a phosphor-coated screen placed at $x$: when the particle hits the screen, we see a flash there. We suppose that $t$ is very large, so that the distance $|x|$ is much larger than the spread of the initial packet $\Psi_0$. (We make this condition precise in Eq.~\eqref{eq:largetime} below.)

\begin{axiom}[Operational definition of momentum]\label{ax:momentum}
If the particle, released at $t=0$ from near the origin, is found at position $x$ after a long time $t$ of free flight, its momentum is defined as
\begin{equation}\label{eq:pdef}
p_x=m\,\frac{x}{t}.
\end{equation}
\end{axiom}

We stress that we do not \emph{assume} that the momentum is given by Eq.~\eqref{eq:pdef}; we \emph{define} it to be so. The definition is inspired by classical physics, where a free particle covers the distance $x$ in time $t$ with velocity $x/t$. But classical physics is used only as an inspiration. From Axioms~\ref{ax:born} and~\ref{ax:momentum} alone we can derive all the rules for momentum. In this way, as Bell suggested~\cite{Bell}, the measurement of momentum is reduced to a measurement of the position $x$.

\subsection{Derivation of the probability density for momentum}

Let $\rho_m(p_x,t)$ be the probability density for momentum. A particle found in the interval $[x,x+\dd x]$ has, by definition~\eqref{eq:pdef}, a momentum in the interval $[p_x,p_x+\dd p_x]$ with $\dd p_x=m\,\dd x/t$. The two probabilities must be equal:
\begin{equation}\label{eq:rhom-rhoc}
\rho_m(p_x,t)\,\dd p_x=\rho(x,t)\,\dd x .
\end{equation}
Since $\dd x/\dd p_x=t/m$ and $\rho=|\Psi|^2$, we obtain
\begin{equation}\label{eq:rhom1}
\rho_m(p_x,t)=\frac{t}{m}\,|\Psi(x,t)|^2 .
\end{equation}

It remains to find $\Psi(x,t)$ from the initial state $\Psi_0(x)$. After $t=0$ the potential is switched off, $U=0$, so the particle is free and obeys
\begin{equation}\label{eq:free-schr}
i\hbar\,\frac{\partial\Psi}{\partial t}=-\frac{\hbar^2}{2m}\,\frac{\partial^2\Psi}{\partial x^2}.
\end{equation}
We solve this equation with the Fourier transform. At every time $t$ we write the wave function as a superposition of plane waves $e^{ipx/\hbar}$,
\begin{equation}\label{eq:fourier-def}
\Psi(x,t)=\frac{1}{\sqrt{2\pi\hbar}}\int \varphi(p,t)\,e^{ipx/\hbar}\,\dd p,
\qquad
\varphi(p,t)=\frac{1}{\sqrt{2\pi\hbar}}\int \Psi(x,t)\,e^{-ipx/\hbar}\,\dd x .
\end{equation}
All integrals run from $-\infty$ to $+\infty$. The function $\varphi(p,t)$ is the Fourier transform of $\Psi$; the second formula is the inverse of the first. At this stage $p$ is only a variable of integration, with the dimension of a momentum. That it is the measured momentum is what we want to derive.

We now substitute the first formula into Eq.~\eqref{eq:free-schr}. The time derivative acts on $\varphi$, and each derivative with respect to $x$ brings down a factor $ip/\hbar$, so that $\partial^2e^{ipx/\hbar}/\partial x^2=-(p^2/\hbar^2)\,e^{ipx/\hbar}$. We obtain
\[
\frac{1}{\sqrt{2\pi\hbar}}\int\left[i\hbar\,\frac{\partial\varphi}{\partial t}-\frac{p^2}{2m}\,\varphi\right]e^{ipx/\hbar}\,\dd p=0
\qquad\text{for every }x .
\]
The left-hand side is the inverse Fourier transform of the expression in the square brackets. A function whose Fourier transform vanishes is itself zero, so the bracket vanishes for every $p$:
\begin{equation}\label{eq:b-eq}
i\hbar\,\frac{\partial\varphi(p,t)}{\partial t}=\frac{p^2}{2m}\,\varphi(p,t).
\end{equation}
The partial differential equation~\eqref{eq:free-schr} has become a simple ordinary differential equation in $t$, one for each $p$. Its solution is
\begin{equation}\label{eq:b-sol}
\varphi(p,t)=\varphi_0(p)\,e^{-ip^2t/2m\hbar},
\qquad
\varphi_0(p)\equiv\varphi(p,0)=\frac{1}{\sqrt{2\pi\hbar}}\int \Psi_0(x')\,e^{-ipx'/\hbar}\,\dd x' .
\end{equation}
Here $\varphi_0(p)$ is obtained from the second formula~\eqref{eq:fourier-def} at $t=0$, where $\Psi(x,0)=\Psi_0(x)$. Each plane wave thus keeps its weight and only acquires a phase, which grows linearly in time. We substitute Eq.~\eqref{eq:b-sol} back into the first formula~\eqref{eq:fourier-def}:
\begin{equation}\label{eq:psi-fourier}
\Psi(x,t)=\frac{1}{2\pi\hbar}\int \dd p\int \dd x'\,\Psi_0(x')\,e^{-ipx'/\hbar}\,e^{i(px-p^2t/2m)/\hbar} .
\end{equation}
The $p$ integral is Gaussian. We complete the square in the exponent:
\[
-\frac{it}{2m\hbar}\,p^2+\frac{i}{\hbar}\,p\,(x-x')=-\frac{it}{2m\hbar}\Big(p-\frac{m(x-x')}{t}\Big)^2+\frac{im(x-x')^2}{2\hbar t}.
\]
Using $\int \dd p\, e^{-itp^2/2m\hbar}=\sqrt{2\pi m\hbar/(it)}$, we obtain
\begin{equation}\label{eq:freeprop}
\Psi(x,t)=\sqrt{\frac{m}{2\pi i\hbar t}}\int \Psi_0(x')\,e^{\frac{im}{2\hbar t}(x-x')^2}\,\dd x' .
\end{equation}
This is the familiar free-particle propagator acting on $\Psi_0$.

We now insert Eq.~\eqref{eq:freeprop} into Eq.~\eqref{eq:rhom1}. We expand $(x-x')^2=x^2-2xx'+x'^2$. The factor $e^{imx^2/2\hbar t}$ does not depend on $x'$ and has modulus one, so it drops out of $|\Psi|^2$. We find
\begin{equation}\label{eq:rhom2}
\rho_m=\left|\frac{1}{\sqrt{2\pi\hbar}}\int \Psi_0(x')\,e^{-i\frac{mxx'}{\hbar t}}\,e^{\frac{imx'^2}{2\hbar t}}\,\dd x'\right|^2 .
\end{equation}
Now we use our definition of momentum, $p_x=mx/t$, so that $mxx'/\hbar t=p_xx'/\hbar$:
\begin{equation}\label{eq:rhom3}
\rho_m(p_x,t)=\left|\frac{1}{\sqrt{2\pi\hbar}}\int \Psi_0(x')\,e^{-\frac{i}{\hbar}p_xx'}\,e^{\frac{imx'^2}{2\hbar t}}\,\dd x'\right|^2 .
\end{equation}

We have assumed that $t$ is very large. Let $a$ be the spread of the initial packet, so that $\Psi_0(x')$ is negligible for $|x'|\gg a$. Then in the integral $|x'|\lesssim a$, and the second phase factor is close to one if
\begin{equation}\label{eq:largetime}
\frac{ma^2}{2\hbar t}\ll 1,\qquad\text{that is,}\qquad t\gg\frac{ma^2}{2\hbar}.
\end{equation}
In this limit ($t\to\infty$), Eq.~\eqref{eq:rhom3} becomes
\begin{equation}\label{eq:rhom-final}
\rho_m(p_x)=\left|\frac{1}{\sqrt{2\pi\hbar}}\int \Psi_0(x')\,e^{-\frac{i}{\hbar}p_xx'}\,\dd x'\right|^2\equiv|\varphi_0(p_x)|^2,
\end{equation}
where $\varphi_0(p_x)$ is the Fourier transform of $\Psi_0$, Eq.~\eqref{eq:b-sol}, evaluated at $p=p_x$. Note that the result no longer depends on $t$, as it should.

We have therefore \emph{derived}, not postulated, that the probability density for momentum is the squared modulus of the Fourier transform of the wave function. We used only Born's rule for position and the operational definition~\eqref{eq:pdef}.

\subsection{Derivation of the momentum operator}

It is now easy to derive the momentum operator. The average of the $N$-th power of momentum ($N=0,1,2,3,\dots$) is
\begin{equation}\label{eq:pN1}
\avg{p_x^N}=\int p_x^N\,\rho_m\,\dd p_x .
\end{equation}
We substitute $\rho_m=\varphi_0^*\varphi_0$ from Eq.~\eqref{eq:rhom-final}:
\begin{align}
\avg{p_x^N}&=\int \dd p_x\left[\frac{1}{\sqrt{2\pi\hbar}}\int \dd x'\,\Psi_0^*(x')e^{ip_xx'/\hbar}\right]
p_x^N\left[\frac{1}{\sqrt{2\pi\hbar}}\int \dd x''\,\Psi_0(x'')e^{-ip_xx''/\hbar}\right]\nonumber\\
&=\frac{1}{2\pi\hbar}\int \dd p_x\int \dd x'\,\Psi_0^*(x')e^{ip_xx'/\hbar}\int \dd x''\,\Psi_0(x'')\left(i\hbar\frac{\partial}{\partial x''}\right)^{\!N} e^{-ip_xx''/\hbar}. \label{eq:pN2}
\end{align}
Here we used the identity
\[
p_x^N e^{-\frac{i}{\hbar}p_xx''}=\left(i\hbar\frac{\partial}{\partial x''}\right)^{\!N} e^{-\frac{i}{\hbar}p_xx''},
\]
which follows because each derivative $i\hbar\,\partial/\partial x''$ brings down one factor $p_x$. Next we integrate by parts $N$ times in $x''$. The boundary terms vanish because $\Psi_0\to0$ at infinity. Each integration by parts moves one derivative onto $\Psi_0$ and changes its sign:
\[
\int \dd x''\,\Psi_0(x'')\left(i\hbar\frac{\partial}{\partial x''}\right)^{\!N} e^{-ip_xx''/\hbar}
=\int \dd x''\,e^{-ip_xx''/\hbar}\left(-i\hbar\frac{\partial}{\partial x''}\right)^{\!N}\Psi_0(x'').
\]
Finally, the $p_x$ integral gives a delta function, $\frac{1}{2\pi\hbar}\int \dd p_x\,e^{ip_x(x'-x'')/\hbar}=\delta(x'-x'')$, and we obtain
\begin{equation}\label{eq:pN}
\avg{p_x^N}=\int \Psi_0^*(x)\left(-i\hbar\frac{\partial}{\partial x}\right)^{\!N}\Psi_0(x)\,\dd x .
\end{equation}
In the special case $N=1$:
\begin{equation}\label{eq:p1}
\avg{p_x}=\int \Psi_0^*(x)\left(-i\hbar\frac{\partial}{\partial x}\right)\Psi_0(x)\,\dd x .
\end{equation}
In this way, using the TOF Gedanken experiment, we have derived the momentum operator $\hat p_x=-i\hbar\,\partial/\partial x$, together with all its powers.

\subsection{Eigenstates and the expansion rule}

We now derive the remaining rules. We begin with the rule that an eigenstate has a definite value. In our approach a definite value has a plain meaning: every run of the experiment gives the same result. In other words, the dispersion (the variance) of the results is zero. The dispersion of the momentum is
\begin{equation}\label{eq:p-disp-def}
(\Delta p_x)^2=\avg{(p_x-\avg{p_x})^2}=\avg{p_x^2}-\avg{p_x}^2 .
\end{equation}
We compute it with Eq.~\eqref{eq:pN} for $N=1$ and $N=2$. Writing $\hat p_x=-i\hbar\,\partial/\partial x$, we have
\begin{equation}\label{eq:p-disp}
(\Delta p_x)^2=\int\Psi_0^*\,\big(\hat p_x-\avg{p_x}\big)^2\,\Psi_0\,\dd x=\int\big|(\hat p_x-\avg{p_x})\Psi_0\big|^2\,\dd x .
\end{equation}
In the last step we integrated by parts once, which moves one factor $\hat p_x-\avg{p_x}$ from $\Psi_0$ onto $\Psi_0^*$; the boundary terms vanish because $\Psi_0\to0$ at infinity. (This is the statement that $\hat p_x$ is Hermitian.) The integrand in Eq.~\eqref{eq:p-disp} is never negative. So the dispersion is zero if and only if $(\hat p_x-\avg{p_x})\Psi_0=0$ everywhere, that is, if and only if
\[
\hat p_x\Psi_0=\avg{p_x}\,\Psi_0 .
\]
Thus \emph{a state has a definite momentum if and only if it is an eigenstate of $\hat p_x$, and the definite momentum is the eigenvalue.}

The eigenstates of $\hat p_x$ are the plane waves $e^{ip_xx/\hbar}$. They are not normalizable, so a real particle can only approach them, by a long wave packet. For a packet of length $L$ the dispersion is of order $\hbar/L$. It goes to zero as $L$ grows: the longer the packet, the more nearly every run gives the same momentum. The same conclusion follows from Eq.~\eqref{eq:rhom-final}: if we substitute $\Psi_0\propto e^{ip_xx/\hbar}$, the momentum amplitude $\varphi_0$ becomes a delta function.

Next, expanding $\Psi_0$ in the eigenstates of $\hat p_x$ is exactly the Fourier transform, and the expansion coefficient is $\varphi_0(p_x)$. We have already shown in Eq.~\eqref{eq:rhom-final} that $|\varphi_0(p_x)|^2$ is the probability density for momentum. So we reach the familiar postulate: \emph{expand the state in eigenstates of the momentum operator; the squared modulus of the coefficient gives the probability density for momentum.} Here it is derived from the operational definition~\eqref{eq:pdef}, which in turn rests only on measuring the position $x$ at time $t$.

\subsection{Three dimensions}

In three dimensions the definition is $\mathbf p=m\mathbf r/t$. The volume elements are related by $\dd^3p=(m/t)^3\dd^3r$, and exactly the same steps give
\begin{equation}\label{eq:3d}
\rho_m(\mathbf p)=\left|\frac{1}{(2\pi\hbar)^{3/2}}\int \Psi_0(\mathbf r')\,e^{-i\mathbf p\cdot\mathbf r'/\hbar}\,\dd^3r'\right|^2,
\qquad \hat{\mathbf p}=-i\hbar\nabla .
\end{equation}

Thus, using the TOF Gedanken experiment, we have derived all the rules for momentum without postulating them. Everything is reduced to a measurement of position.

\section{Energy}\label{sec:energy}

In this section we give an operational definition of energy and derive all the familiar rules for it. We treat two cases separately. In Sec.~\ref{sec:energy-scatt} the particle can fly away to infinity (its energy lies in the continuous spectrum). Here we use a TOF experiment, Green's functions, and the method of stationary phase. In Sec.~\ref{sec:energy-bound} the particle is in a superposition of bound states (discrete spectrum). Here we use a slow, adiabatic change of the potential. In Sec.~\ref{sec:energy-operator} we put the two results together and derive the energy operator. Again, the measurement of energy is reduced to a measurement of position only, as Bell suggested.

\subsection{Energy of a particle that escapes to infinity}\label{sec:energy-scatt}

\subsubsection*{The experiment and the definition}

\begin{figure}[t]
\centering
\begin{tikzpicture}[>=Stealth,scale=1.0]
  \draw[->] (-5.5,0) -- (8.4,0) node[below] {$x$};
  \draw[->] (0,-2.0) -- (0,2.6) node[left] {$U(x)$};
  \draw[very thick,black!75,domain=-5.3:5.3,samples=150]
     plot (\x,{-1.6*exp(-0.5*(\x+0.6)^2)+0.8*exp(-1.2*(\x-1.6)^2)-0.5*exp(-0.8*(\x-3.0)^2)});
  \draw[dashed,red!70!black] (-5.3,1.3) -- (8.0,1.3) node[right] {$E$};
  \draw[thick,blue!70!black,domain=-1.3:1.3,samples=60]
     plot (\x,{1.3*exp(-3.5*(\x)^2)});
  \node[blue!70!black,font=\small] at (-1.35,1.65) {$|\Psi_0|^2$};
  \fill[green!25] (7.4,-0.8) rectangle (7.65,2.2);
  \draw (7.4,-0.8) rectangle (7.65,2.2);
  \node[font=\small,align=center] at (7.52,2.6) {found at $x$};
  \node[font=\small] at (6.0,-0.6) {$U\approx 0$};
  \draw[->,thick,red!70!black] (1.6,-1.6) -- node[below,font=\small]{after the time $t$} (7.2,-1.6);
\end{tikzpicture}
\caption{TOF Gedanken experiment for the energy of a particle that can escape to infinity. The potential $U(x)$ vanishes far from the origin. After a long time $t$ the particle is found at a distance $x$, so far that $U(x)\approx0$ there. The energy is \emph{defined} as $E=mx^2/2t^2$.}
\label{fig:energy-tof}
\end{figure}
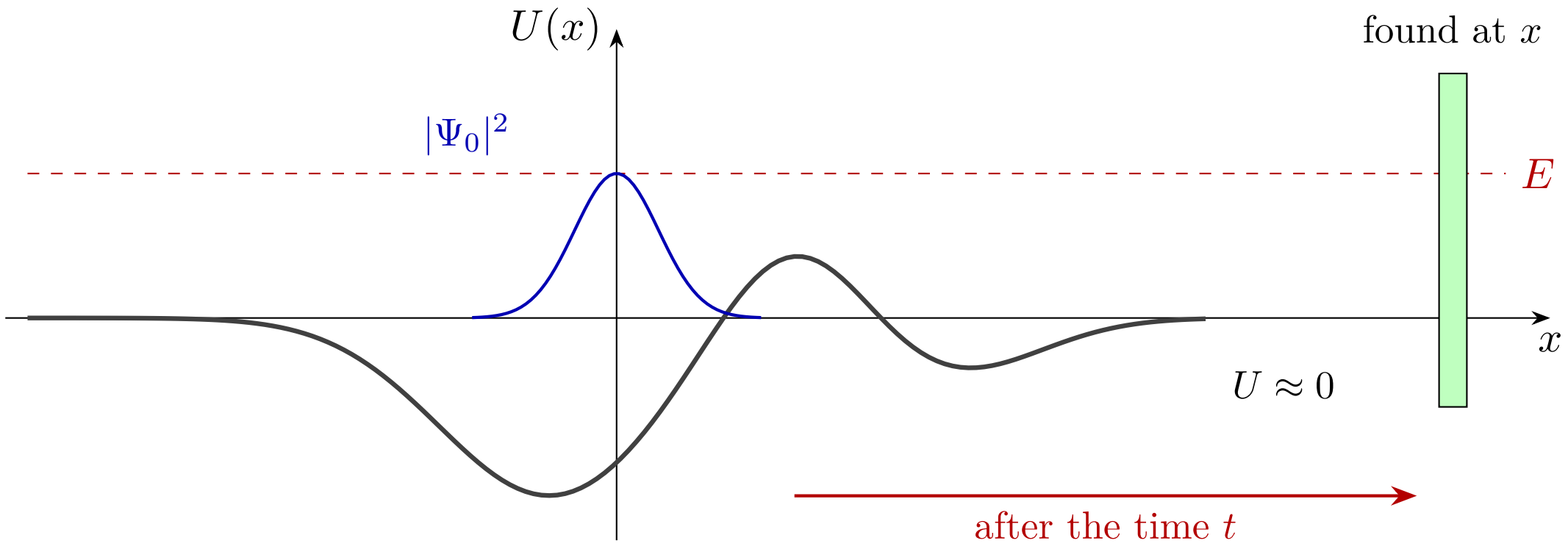

We consider one dimension; the three-dimensional case is obtained in the same way, \emph{mutatis mutandis}. The potential energy $U(x)$ vanishes far away, $U(x)\to0$ as $x\to\pm\infty$, fast enough for the particle to move freely there (a short-range potential). At $t=0$ the particle is in the state $\Psi_0(x)$, localized near the origin, as in Fig.~\ref{fig:tof-momentum}. Axiom~\ref{ax:born} still holds: the particle obeys the Schr\"odinger equation $i\hbar\,\partial_t\Psi=\hat H\Psi$ with $\hat H=-\frac{\hbar^2}{2m}\partial_x^2+U(x)$, and Born's rule holds for position (only for position). After a long time $t$ we measure the position $x$ of the particle, which is then far away, where $U(x)\approx0$ (Fig.~\ref{fig:energy-tof}).

\begin{axiom}[Operational definition of energy, continuous spectrum]\label{ax:energy}
We wait for a very long time $t$ and then measure the position of the particle. It is found at a position $x$ so far away that $U(x)\approx0$ there. The energy of the particle is defined as
\begin{equation}\label{eq:Edef}
E=\frac{mx^2}{2t^2}.
\end{equation}
The definition is meant in the limit $t\to\infty$, and therefore $x\to\infty$; how long $t$ must be is made precise below.
\end{axiom}

The definition reads only a position and a time. It is the kinetic energy of a classical particle that has moved freely, with constant velocity $x/t$, from the origin to the point $x$. In quantum mechanics this is a definition, not a statement about any velocity the particle had. Note that the measurement of energy is again reduced to a measurement of position. Our task is to find the probability density $f(E)$ that the definition implies, using only Axiom~\ref{ax:born}. We first consider the particle found on the right, $x\to+\infty$.

\subsubsection*{The Green's function}

The solution of the Schr\"odinger equation can be written with the Green's function $G(x,x';t)$:
\begin{equation}\label{eq:green}
\Psi(x,t)=\int G(x,x';t)\,\Psi_0(x')\,\dd x' .
\end{equation}
We build $G$ from the eigenfunctions of $\hat H$. This is a standard mathematical procedure. We do \emph{not} yet use the fact that $\hat H$ is the energy operator; this will follow later. So far $\hat H$ is just the operator that generates the motion in the Schr\"odinger equation, and we use only one of its mathematical properties: it is Hermitian, so that its eigenfunctions form a complete set. Let its eigenfunctions be $\Phi_a$ and its eigenvalues $\varepsilon_a$, $\hat H\Phi_a=\varepsilon_a\Phi_a$, where the label $a$ may be discrete or continuous. Then the Green's function is
\begin{equation}\label{eq:green-general}
G(x,x';t)=\sum_a\Phi_a(x)\,\Phi_a^*(x')\,e^{-i\varepsilon_at/\hbar}.
\end{equation}
One checks directly that this satisfies the Schr\"odinger equation, and that it reduces to $\delta(x-x')$ at $t=0$ by completeness.

For a short-range potential the spectrum consists of bound (stationary, normalizable) states $\Phi_n$, with $\hat H\Phi_n=\varepsilon_n\Phi_n$, and of a continuum $\Phi^{(\sigma)}_\varepsilon$, with $\hat H\Phi^{(\sigma)}_\varepsilon=\varepsilon\Phi^{(\sigma)}_\varepsilon$ and $\varepsilon>0$. For each energy $\varepsilon>0$ there are two independent continuum solutions, labelled by $\sigma=\pm$, which describe the two directions of motion. Since $U\to0$ far away, these states become plane waves there, and we normalize them as
\begin{equation}\label{eq:asympt}
\Phi^{(+)}_\varepsilon(x)\;\longrightarrow\;\frac{1}{\sqrt{2\pi\hbar}}\left(\frac{m}{2\varepsilon}\right)^{1/4}e^{ix\sqrt{2m\varepsilon}/\hbar},\qquad x\to+\infty .
\end{equation}
The factor $(m/2\varepsilon)^{1/4}$ normalizes the states on the energy scale, $\int\Phi^{(\sigma)*}_\varepsilon\Phi^{(\sigma')}_{\varepsilon'}\,\dd x=\delta_{\sigma\sigma'}\delta(\varepsilon-\varepsilon')$: it is $(\dd p/\dd\varepsilon)^{1/2}$ with $p=\sqrt{2m\varepsilon}$.

\begin{remark}
When $U\neq0$, a solution that is a pure right-moving wave at $x\to+\infty$ will in general also contain an incoming and a reflected part elsewhere. The precise statement we need is this: $\Phi^{(+)}_\varepsilon$ is the solution whose \emph{outgoing} part at $x\to+\infty$ is the wave~\eqref{eq:asympt}, while $\Phi^{(-)}_\varepsilon$ has no outgoing part there (it leaves to the left). These are the ``out'' states of scattering theory. In the free case, $U=0$, the states $\Phi^{(\pm)}_\varepsilon$ are simply plane waves.
\end{remark}

With this notation, the Green's function~\eqref{eq:green-general} becomes
\begin{equation}\label{eq:green-split}
G(x,x';t)=\sum_n\Phi_n(x)\Phi_n^*(x')e^{-i\varepsilon_nt/\hbar}
+\sum_{\sigma=\pm}\int_0^\infty\Phi^{(\sigma)}_\varepsilon(x)\,\Phi^{(\sigma)*}_\varepsilon(x')\,e^{-i\varepsilon t/\hbar}\,\dd\varepsilon .
\end{equation}

\subsubsection*{The wave function far away}

Far away, $x\to+\infty$. There the bound states vanish exponentially. A continuum state may still contain left-moving waves $e^{-ix\sqrt{2m\varepsilon}/\hbar}$, but these give no contribution at long times: as we shall see, their phase has no stationary point for $x>0$. Only the outgoing wave~\eqref{eq:asympt} of $\Phi^{(+)}_\varepsilon$ remains, and
\begin{equation}\label{eq:green-asympt}
G(x,x';t)\;\simeq\;\frac{1}{\sqrt{2\pi\hbar}}\int_0^\infty\Phi^{(+)*}_\varepsilon(x')\left(\frac{m}{2\varepsilon}\right)^{1/4}e^{i(x\sqrt{2m\varepsilon}-\varepsilon t)/\hbar}\,\dd\varepsilon .
\end{equation}
Now we use our definition of energy: a particle found at $x$ at the time $t$ has, by definition, the energy $E=mx^2/2t^2$, so $x=t\sqrt{2E/m}$. Then $x\sqrt{2m\varepsilon}=2t\sqrt{E\varepsilon}$, and the phase is a complete square:
\begin{equation}\label{eq:green-E}
x\sqrt{2m\varepsilon}-\varepsilon t=\left[E-\left(\sqrt\varepsilon-\sqrt E\right)^2\right]t .
\end{equation}
Hence
\begin{equation}\label{eq:green-square}
G(x,x';t)\simeq\frac{e^{iEt/\hbar}}{\sqrt{2\pi\hbar}}\int_0^\infty\Phi^{(+)*}_\varepsilon(x')\left(\frac{m}{2\varepsilon}\right)^{1/4}e^{-i(\sqrt\varepsilon-\sqrt E)^2t/\hbar}\,\dd\varepsilon .
\end{equation}
This form makes the physics transparent. The phase is stationary at a single point, $\varepsilon=E$. At long times the exponential oscillates rapidly everywhere else, and contributions from different $\varepsilon$ cancel. Finding the particle at $x$ at the time $t$ therefore selects, out of all the eigenstates of $\hat H$, those with eigenvalue $\varepsilon=E$, where $E$ is the operationally defined energy~\eqref{eq:Edef}. (For a left-moving wave the phase would be $-x\sqrt{2m\varepsilon}-\varepsilon t$, which has no stationary point for $x>0$; this justifies dropping such waves above.)

We evaluate the integral by the method of stationary phase (or, more rigorously, by the method of steepest descent~\cite{Ablowitz}). Near $\varepsilon=E$ the slowly varying factor $\Phi^{(+)*}_\varepsilon(x')(m/2\varepsilon)^{1/4}$ may be replaced by its value at $\varepsilon=E$:
\begin{equation}\label{eq:green-sp}
G(x,x';t)\simeq\frac{e^{iEt/\hbar}}{\sqrt{2\pi\hbar}}\,\Phi^{(+)*}_E(x')\left(\frac{m}{2E}\right)^{1/4}\int_0^\infty e^{-i(\sqrt\varepsilon-\sqrt E)^2t/\hbar}\,\dd\varepsilon .
\end{equation}
The remaining integral is a Fresnel integral. We substitute $u=\sqrt\varepsilon-\sqrt E$, so that $\dd\varepsilon=2\sqrt\varepsilon\,\dd u\simeq2\sqrt E\,\dd u$ near the stationary point; at long times the lower limit $u=-\sqrt E$ may be moved to $-\infty$. Then
\[
\int_0^\infty e^{-i(\sqrt\varepsilon-\sqrt E)^2t/\hbar}\,\dd\varepsilon\simeq2\sqrt E\int_{-\infty}^{\infty}e^{-iu^2t/\hbar}\,\dd u=2\sqrt E\,\sqrt{\frac{\pi\hbar}{t}}\,e^{-i\pi/4}.
\]
Inserting this into Eq.~\eqref{eq:green-sp} and then into Eq.~\eqref{eq:green}, we obtain the wave function far away:
\begin{equation}\label{eq:psi-large-t}
\Psi(x,t)\simeq\left(\frac{m}{2E}\right)^{1/4}\sqrt{\frac{2E}{t}}\;e^{i(Et/\hbar-\pi/4)}\int\Phi^{(+)*}_E(x')\,\Psi_0(x')\,\dd x' ,
\end{equation}
where $E=mx^2/2t^2$. The integral is the projection of the initial state onto the outgoing eigenstate of $\hat H$ with eigenvalue $E$.

\subsubsection*{The energy distribution}

We now use Born's rule for position, at the single time $t$. The probability to find the particle between $x$ and $x+\dd x$ is $|\Psi(x,t)|^2\dd x$. By the definition~\eqref{eq:Edef}, at fixed $t$ each position $x$ corresponds to one energy $E$, with $x=t\sqrt{2E/m}$ and $\dd x/\dd E=t/\sqrt{2mE}$. The probability density $f(E)$ of the energy therefore satisfies
\begin{equation}\label{eq:fE1}
f(E)\,\dd E=|\Psi(x,t)|^2\,\dd x ,
\end{equation}
that is,
\begin{equation}\label{eq:fE2}
f(E)=\frac{t}{\sqrt{2mE}}\,|\Psi(x,t)|^2 .
\end{equation}
Now we insert Eq.~\eqref{eq:psi-large-t}. The prefactors cancel exactly,
$\frac{t}{\sqrt{2mE}}\cdot\sqrt{\frac{m}{2E}}\cdot\frac{2E}{t}=1$, and we obtain
\begin{equation}\label{eq:fplus}
f_+(E)=\left|\int\Phi^{(+)*}_E(x')\,\Psi_0(x')\,\dd x'\right|^2 .
\end{equation}
The subscript $+$ reminds us that the particle was found on the right. A particle found on the left, $x\to-\infty$, gives in the same way the density $f_-(E)$ with $\Phi^{(-)}_E$, the state that leaves to the left. The general result is
\begin{equation}\label{eq:fsigma}
f_\sigma(E)=\left|\int\Phi^{(\sigma)*}_E(x')\,\Psi_0(x')\,\dd x'\right|^2=|\braket{E,\sigma}{\Psi_0}|^2 .
\end{equation}
In the last step we used Dirac notation $\braket{E,\sigma}{\Psi_0}$ for the amplitude $\int\Phi^{(\sigma)*}_E(x')\Psi_0(x')\dd x'$.

\begin{remark}[Arrival times, and how to measure position at a fixed time]
In many time-of-flight experiments one records instead the time $t$ at which the particle reaches a detector at a fixed distance $x$. This gives the same energy distribution. By Born's rule for position and the continuity equation, the probability that the particle passes the detector between $t$ and $t+\dd t$ is $J(x,t)\,\dd t$, where $J=(\hbar/m)\,\mathrm{Im}(\Psi^*\partial_x\Psi)$ is the probability current, provided the current is positive. From Eq.~\eqref{eq:psi-large-t}, the phase of $\Psi$ is $mx^2/2\hbar t$ up to a constant, so $J\simeq(x/t)|\Psi|^2>0$: far away, the probability flows outward with the classical velocity $x/t$, in agreement with the flux-across-surfaces theorem~\cite{DaumerFlux}. At fixed $x$ we have $|\dd E/\dd t|=2E/t$, and the condition $f(E)\,\dd E=J\,\dd t$ gives again Eq.~\eqref{eq:fE2}. We use the position at a fixed time in the main text because it needs Born's rule at a single time only, and avoids the subtle questions about arrival times in quantum mechanics~\cite{MugaLeavens}.

How is a position measured at a fixed time? With cold atoms this is the standard method: at the chosen time $t$ a short laser pulse lights up the whole region, and a camera records where the atoms are~\cite{BlochRMP}. The pulse is much shorter than the time of flight, so the measurement is, to a good approximation, made at a single time.
\end{remark}

\subsubsection*{What has been derived}

Eq.~\eqref{eq:fsigma} is \emph{derived}. It is the familiar postulate for the energy in the continuous spectrum: to obtain the probability density for the energy, we first find the eigenstates of the Hamiltonian and then project $\Psi_0$ onto them; the squared modulus of the amplitude $\braket{E,\sigma}{\Psi_0}$ is the probability density. Here it is not postulated. It follows from the TOF Gedanken experiment, the operational definition~\eqref{eq:Edef}, and Axiom~\ref{ax:born}. The eigenstates of $\hat H$ entered only through the Green's function, that is, through the time evolution. The stationary phase then picked out the eigenvalue $\varepsilon=E$ that matches the measured position. This is how the generator of the motion becomes the operator of energy. The measurement of energy has been reduced to a measurement of position, as Bell suggested.

Three remarks make the result precise.

\emph{The condition of long times.} The stationary-phase peak in Eq.~\eqref{eq:green-square} has a width in $\varepsilon$ of order $\sqrt{E\hbar/t}$. The approximation is valid when this width is small compared with the energy scale on which $\Phi^{(+)}_\varepsilon(x')$ changes for $x'$ inside the initial packet. Near a narrow resonance of width $\Gamma$ this scale is $\Gamma$, and the condition requires $t$ long compared with the lifetime $\hbar/\Gamma$. This is physically natural: the energy of a quasi-bound state cannot be resolved before the state has decayed.

\emph{The bound states are missing.} Summing over both directions, the total probability to find the particle far away is $\sum_\sigma\int f_\sigma\,\dd E=1-\sum_n|\braket{\Phi_n}{\Psi_0}|^2$, by completeness. The missing part belongs to the bound states, which never fly far away. These are the subject of the next subsection.

\emph{Relation to rigorous scattering theory.} We are not aware of an earlier derivation of Eq.~\eqref{eq:fsigma} from an operational definition of energy, nor of one by the method of stationary phase. A rigorous counterpart of the underlying mathematics, in the language of operator theory, follows from Dollard's scattering-into-cones theorem and the asymptotic velocity of scattering theory~\cite{Dollard,DerezinskiGerard}. Our derivation is elementary, and its aim is different: not to describe the behaviour of states at late times, but to show where the energy postulate comes from.

\subsection{Energy of a particle in a superposition of bound states}\label{sec:energy-bound}

We now turn to a particle trapped in a potential well, in a superposition of bound (stationary) states,
\begin{equation}\label{eq:bound-sup}
\Psi_0=\sum_nc_n\Phi_n,\qquad \hat H\Phi_n=\varepsilon_n\Phi_n .
\end{equation}
Such a particle never flies far away, so the method of Sec.~\ref{sec:energy-scatt} cannot be used directly. We will show that the possible energies are the eigenvalues $\varepsilon_n$, and that the probability of $\varepsilon_n$ is $|\braket{\Phi_n}{\Psi_0}|^2=|c_n|^2$.

The idea is to change the potential slowly until the particle can escape, one level at a time, and then to measure the energy of the escaping particle with the time-of-flight experiment of Sec.~\ref{sec:energy-scatt}. For this we need only two things beyond what we already have:
\begin{itemize}
\item one new axiom: a slow (adiabatic) change of the potential does not change the probabilities of the energy levels (Axiom~\ref{ax:adiab} below);
\item one obvious remark: if a quantity has a fixed value, its average is equal to this value.
\end{itemize}
Everything else will be derived.

\subsubsection*{(i) Motivation from classical physics: a slowly compressed gas}

Consider a classical gas in a cylinder closed by a piston. For simplicity, think of a single molecule that moves back and forth along the axis of the cylinder, between the bottom and the piston, with speed $v$. Let $L$ be the distance between them. Now we push the piston in very slowly, much more slowly than the molecule moves. At every collision with the moving piston the molecule gains a little speed. A short calculation (or the theory of adiabatic invariants) shows that the product $vL$ stays constant. Equivalently, the action
\[
J=\oint p\,\dd q=2mvL
\]
is an adiabatic invariant. So when $L$ decreases, $v$ increases, and the energy $\tfrac12mv^2\propto1/L^2$ grows.

Now take many molecules, with different speeds, and group them into cells according to the value of $J$. During the slow compression every molecule keeps its own value of $J$. A molecule in a given cell stays in that cell; molecules do not jump from one cell to another. What changes is the energy that belongs to each cell, not the number of molecules in it. In other words, the probability distribution over the cells is carried along unchanged. This is also why the entropy $S\sim\log|W|$ of the gas does not change in a slow compression: the phase-space volume $|W|$ of each group of cells stays the same, although its shape changes.

The lesson is simple: \emph{in a slow change, the energies change, but the probabilities do not.} We transfer this lesson to quantum mechanics as a definition.

\begin{axiom}[Adiabatic changes]\label{ax:adiab}
Let a system be in some state $\Psi_0$, and let its potential be changed adiabatically (slowly). The possible energies change, but the probability of each of them does not: the probability that the system has its $n$-th energy before the change equals the probability that it has its $n$-th energy after the change.
\end{axiom}

Again, we do not assume this; we \emph{define} it to be so.

\subsubsection*{(ii) The quantum adiabatic theorem as a mathematical tool}

Let the particle be in the superposition~\eqref{eq:bound-sup}, and let us change the potential slowly from $U(x)$ to some new potential $\tilde U(x)$. The quantum adiabatic theorem~\cite{BornFock} states that the new state is
\begin{equation}\label{eq:adiab-thm}
\Psi_0=\sum_nc_n\Phi_n\;\longrightarrow\;\tilde\Psi_0=\sum_nc_n\,e^{i\delta_n}\tilde\Phi_n ,
\end{equation}
where $\tilde\Phi_n$ are the eigenstates of the new Hamiltonian $\hat{\tilde H}$, with eigenvalues $\tilde\varepsilon_n$. The coefficients $c_n$ are the \emph{same}; only phases $\delta_n$ have appeared. (They include the dynamical phase $-\frac1\hbar\int\varepsilon_n(t')\dd t'$ and, in general, a geometric phase.) The theorem requires that the levels do not cross during the change. In one dimension this is automatic, because bound states in one dimension are never degenerate: the $n$-th level stays the $n$-th level during any smooth deformation.

We stress that this is only a mathematical statement about solutions of the Schr\"odinger equation. We do \emph{not} use that $|c_n|^2$ is a probability; this is what we want to prove.

\subsubsection*{(iii) First step: a slow deformation into a box}

We slowly deform the potential $U(x)$ into an infinite square well (a box) of width $L$. By the adiabatic theorem the state becomes
\begin{align}
\Psi_0=\sum_nc_n\Phi_n\;\to\;\sum_nc_ne^{i\delta_n}\sqrt{\frac{2}{L}}\sin\frac{n\pi x}{L}
=\sum_nc_ne^{i(\delta_n-\pi/2)}\left(\frac{1}{\sqrt{2L}}e^{\frac{i}{\hbar}\frac{n\pi\hbar}{L}x}-\frac{1}{\sqrt{2L}}e^{-\frac{i}{\hbar}\frac{n\pi\hbar}{L}x}\right), \label{eq:box}
\end{align}
for $0<x<L$. The energy levels of the box are
\begin{equation}\label{eq:box-levels}
\tilde\varepsilon_n=\frac{n^2\pi^2\hbar^2}{2mL^2}=\frac{p_n^2}{2m},\qquad p_n=\frac{n\pi\hbar}{L}.
\end{equation}
Each term of Eq.~\eqref{eq:box} looks like a pair of plane waves with momenta $\pm p_n$. The box is chosen because its levels have this simple, classical meaning: a particle bouncing between the walls with momentum $\pm p_n$ has the energy $p_n^2/2m$.

\subsubsection*{(iv) Why the particle must be released slowly}

It is tempting to switch the box off suddenly and to measure the momentum by the TOF experiment of Sec.~\ref{sec:momentum}. If the plane waves in Eq.~\eqref{eq:box} extended over all space, the TOF experiment would give $p_x=\pm p_n$ with probability $|c_ne^{i(\delta_n-\pi/2)}|^2=|c_n|^2$, and hence the energy $\tilde\varepsilon_n$ with probability $|c_n|^2$.

\begin{figure}[t]
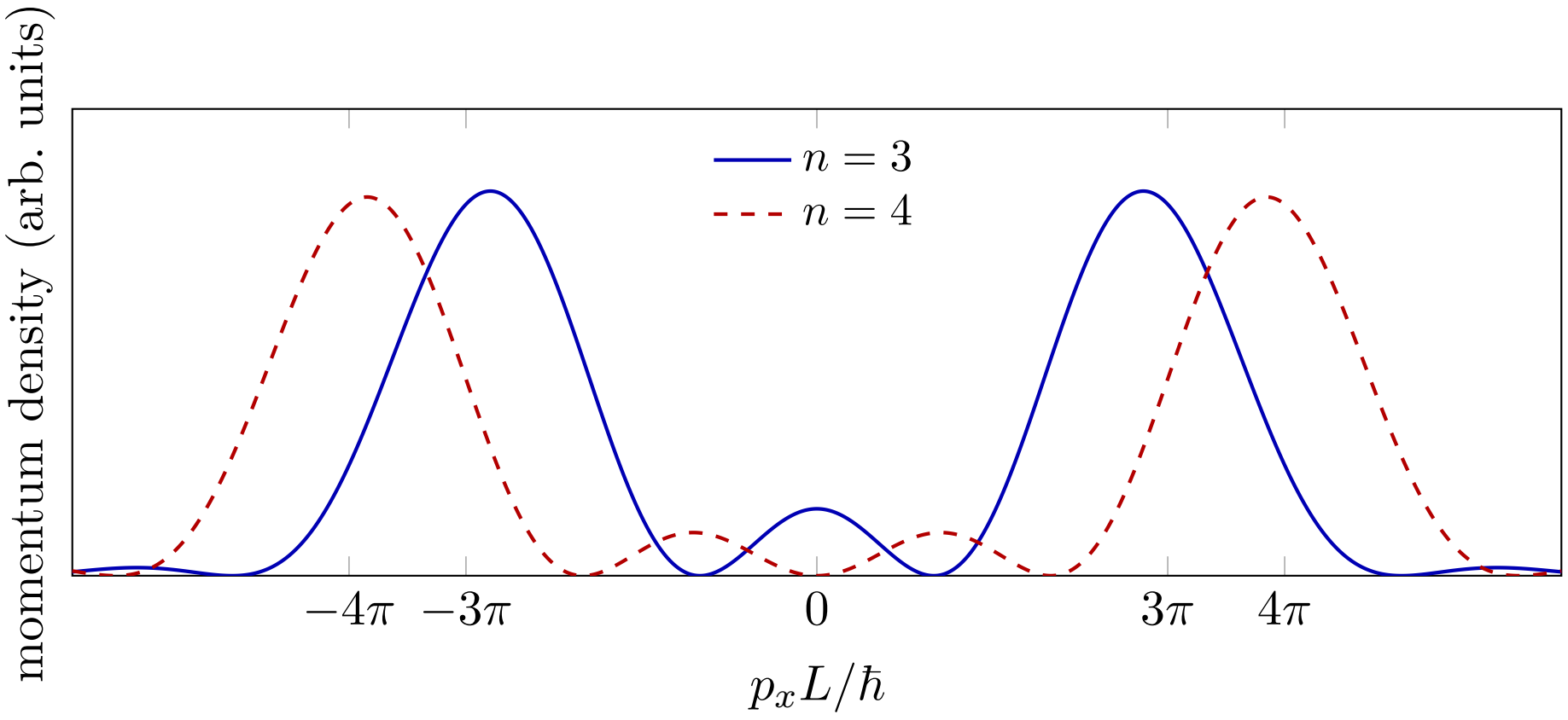

\centering

\caption{Momentum distributions $|\varphi_n(p_x)|^2$ of the box states $\sqrt{2/L}\sin(n\pi x/L)$, $0<x<L$, for $n=3$ and $n=4$. The peaks lie near $p_x=\pm n\pi\hbar/L$, but their width is comparable to their spacing, so the distributions of neighbouring levels overlap strongly. This is why a sudden release does not tell us the level.}
\label{fig:box}
\end{figure}

But the sine waves are cut off at the walls $x=0$ and $x=L$. A sudden release starts the free motion from this cut-off state. Its Fourier transform is therefore not a pair of delta functions, but a pair of peaks of width of order $2\pi\hbar/L$, while neighbouring levels are only $\pi\hbar/L$ apart (Fig.~\ref{fig:box}). The peaks of different $n$ overlap and interfere, so a single TOF result does not tell us the level. Making the box larger does not help, since both the width and the spacing scale as $1/L$. A sudden change mixes the levels. The cure is to let the particle out \emph{slowly}.

\subsubsection*{(v) Second step: a slow release, and the measurement of energy}

\begin{figure}[t]
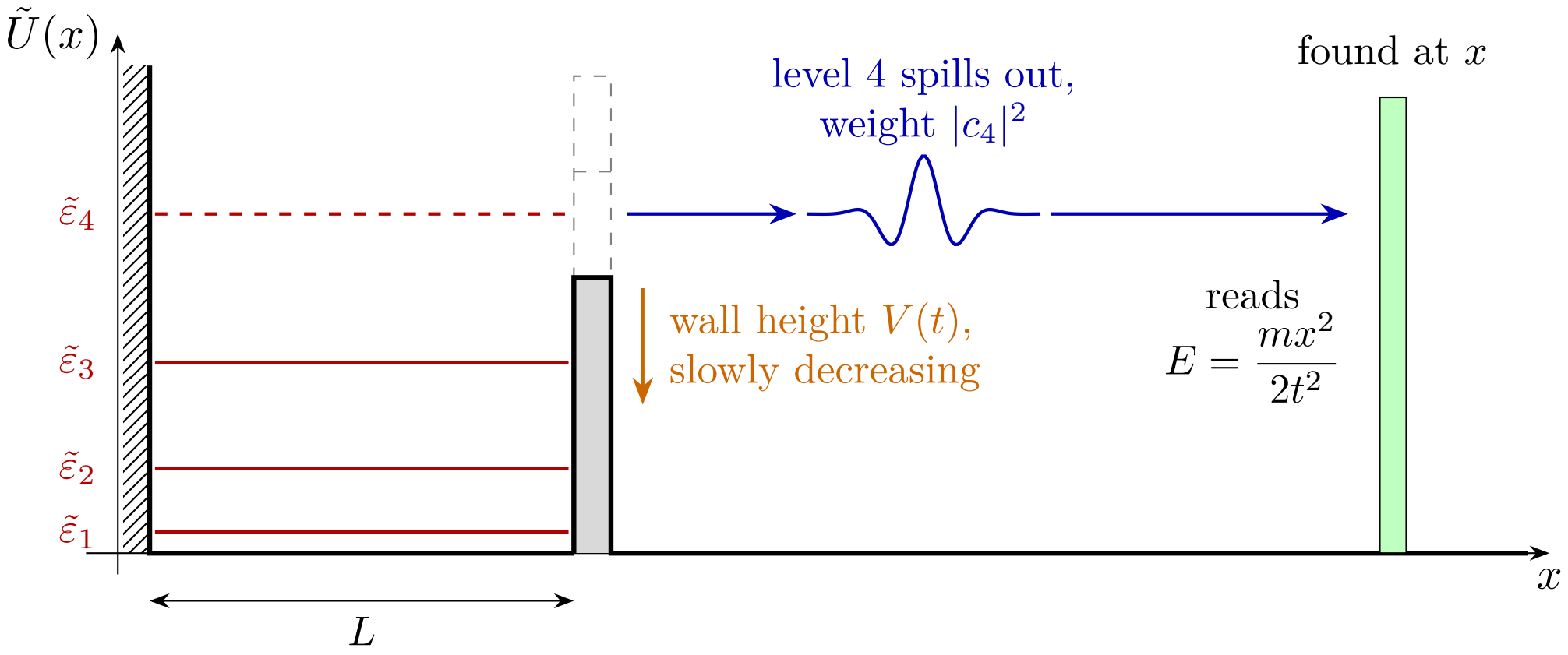

\centering
%
\caption{The adiabatic time-of-flight (ATOF) experiment. First, the original potential is slowly deformed into a box of width $L$. Then the right wall of the box is slowly lowered; its height $V(t)$ decreases from very high (dashed) to zero. When $V(t)$ comes down to the energy of a level, that level spills over (or tunnels through) the wall and leaves; the highest level leaves first. The escaping particle flies far away, where its position is measured after a long time; its energy follows from the time-of-flight definition $E=mx^2/2t^2$. Different levels leave at different moments, so they do not mix.}
\label{fig:atof}
\end{figure}

We now lower the right wall of the box slowly (Fig.~\ref{fig:atof}). We replace the infinite right wall by a thin barrier of height $V(t)$, which starts very high and decreases slowly to zero. To the right of the barrier the potential is zero, and far away the position of the particle is measured.

While the top of the barrier is still well above the level $\tilde\varepsilon_n$, the part of the wave function on that level stays inside the box. The lowering is slow, so the adiabatic theorem still applies to all the levels that remain inside: their coefficients keep their moduli $|c_n|$. When $V(t)$ comes down to the energy of the highest occupied level, that level spills over the barrier (or tunnels through it) and leaves the box. Then the next level leaves, and so on, from the top down. Different levels leave at different moments, so their outgoing waves are separated in time and do not interfere. The part of the wave function that leaves from level $n$ carries the weight $|c_ne^{i\delta_n}|^2=|c_n|^2$ (the total probability is conserved, and nothing is lost to the other levels).

The escaping particle flies freely, and after a long time $t$ it is found at a large distance $x$. By the definition~\eqref{eq:Edef} of Sec.~\ref{sec:energy-scatt}, its energy is $E=mx^2/2t^2$. (At long times it does not matter whether $t$ is counted from the moment of escape or from the start of the release.) The particle leaves level $n$ with the energy that this level has at the moment of escape; we call it $E_n^{\rm out}$. This energy is sharp: the slower the wall is lowered, the longer the particle needs to leak out, and the narrower its energy spread. The values $E_n^{\rm out}$ are different for different $n$ and are ordered like the levels. So each reading is a genuine energy, and it also tells us from which level the particle came.

By Born's rule for position, the probability of the reading $E_n^{\rm out}$ is the weight of the corresponding outgoing wave:
\begin{equation}\label{eq:pn-out}
P\big(E=E_n^{\rm out}\big)=|c_n|^2 .
\end{equation}
(This is a real experimental technique: in Rydberg atoms, the populations of the levels are measured by ``selective field ionization,'' in which a slowly increasing electric field frees one level after another~\cite{Gallagher}. In the same spirit, the band populations of cold atoms in an optical lattice are measured by switching the lattice off slowly and then imaging the atoms after a time of flight~\cite{Sander,BlochRMP}.)

\subsubsection*{(vi) The probabilities of the original energies}

The whole procedure, the deformation into a box and the lowering of the wall, is a slow change of the potential. By Axiom~\ref{ax:adiab}, the probability that the particle has its $n$-th energy before the change equals the probability that it has its $n$-th energy at the end, when the reading is $E_n^{\rm out}$. By Eq.~\eqref{eq:pn-out}, this probability is $|c_n|^2$. Since $c_n=\braket{\Phi_n}{\Psi_0}$, the probability that the particle in the original well has its $n$-th energy is
\begin{equation}\label{eq:pn}
p_n=|\braket{\Phi_n}{\Psi_0}|^2 .
\end{equation}

We emphasize the role of each ingredient. Axiom~\ref{ax:adiab} does not presuppose Eq.~\eqref{eq:pn}. If the quantum adiabatic theorem were false, the same axiom together with the same measurement would have given some other probabilities $p_n\neq|c_n|^2$. It is the purely mathematical content of the adiabatic theorem that makes the probabilities come out as $|c_n|^2$.

\subsubsection*{(vii) Eigenstates of $\hat H$ have a fixed energy}

Now let the particle be in one of the eigenstates, $\Psi_0=\Phi_k$. Then $c_n=\delta_{nk}$: $c_k=1$ and all the other coefficients vanish. In every run of the experiment the reading is the same energy, $E_k^{\rm out}$. Hence at the end of the slow change the particle has a fixed energy. By Axiom~\ref{ax:adiab} the probability is carried back unchanged: before the change, the particle has its $k$-th energy with probability one. We conclude that \emph{the eigenstates of the Hamiltonian are states of fixed energy.} A superposition with two or more non-zero coefficients, on the other hand, gives different readings in different runs, and its energy is not fixed.

\subsubsection*{(viii) The value of the energy}

It remains to find the value of the fixed energy of the state $\Phi_k$ in the original well. (The reading $E_k^{\rm out}$ is the energy at the end of the slow change; during a slow change the energies change, so it is not the energy we are looking for.) Here we use the obvious remark: \emph{if a quantity has a fixed value, its average is equal to this value.} So we only need the average energy of the state $\Phi_k$. As in classical physics, the energy is the sum of the kinetic and the potential energy, so its average is $\avg E=\avg T+\avg U$. The average kinetic energy is $\avg{p_x^2}/2m$, which we know from the time-of-flight experiment of Sec.~\ref{sec:momentum} (Eq.~\eqref{eq:pN} with $N=2$). The average potential energy is $\int U|\Phi_k|^2\dd x$, by Born's rule for position. Therefore
\begin{equation}\label{eq:avgE-n}
\avg E=\avg T+\avg U=\bra{\Phi_k}\frac{\hat p_x^2}{2m}\ket{\Phi_k}+\bra{\Phi_k}U(x)\ket{\Phi_k}=\bra{\Phi_k}\hat H\ket{\Phi_k}=\varepsilon_k .
\end{equation}
Since the energy of $\Phi_k$ is fixed, it equals this average. Hence the $k$-th energy of the particle in the original well is the eigenvalue $\varepsilon_k$. Since the levels are non-degenerate, different levels have different energies.

Putting (vi)--(viii) together: for a particle in the state~\eqref{eq:bound-sup}, the possible results of an energy measurement are the eigenvalues $\varepsilon_n$ of the Hamiltonian, and the probability of the result $\varepsilon_n$ is $|\braket{\Phi_n}{\Psi_0}|^2$. These are exactly the familiar rules for the discrete spectrum. We have derived them from a single new axiom, Axiom~\ref{ax:adiab}, together with the remark that a fixed value equals its average. As a check, the average of the measured energies, $\sum_n|c_n|^2\varepsilon_n=\bra{\Psi_0}\hat H\ket{\Psi_0}$, equals $\avg T+\avg U$ for \emph{every} state, not only for the eigenstates that we used.

We call this procedure the \emph{adiabatic time-of-flight} (ATOF) Gedanken experiment. It can be summarized in four steps:
\begin{enumerate}
\item Given the potential $U(x)$, calculate the eigenvalues $\varepsilon_n$ of the Hamiltonian.
\item Slowly deform the potential into a box, as in Eq.~\eqref{eq:box}.
\item Slowly lower one wall of the box, and measure the energy of the escaping particle by its time of flight, $E=mx^2/2t^2$.
\item If the reading is $E_n^{\rm out}$, the $n$-th value in increasing order, the measured energy of the original particle is $\varepsilon_n$.
\end{enumerate}
Again, the measurement of energy has been reduced to a measurement of position only.

\begin{figure}[t]
\centering
\begin{tikzpicture}[>=Stealth,scale=0.82]
  \begin{scope}
    \draw[->] (-3.0,0) -- (3.2,0) node[below] {$x$};
    \draw[->] (0,-3.3) -- (0,1.0) node[left] {$U(x)$};
    \draw[very thick,black!75,domain=-2.9:2.9,samples=120]
       plot (\x,{-3.0*exp(-0.55*(\x)^2)});
    \draw[thick,red!70!black] (-0.666,-2.35) -- (0.666,-2.35) node[right,font=\small] {$\varepsilon_1$};
    \draw[thick,red!70!black] (-1.096,-1.55) -- (1.096,-1.55) node[right,font=\small] {$\varepsilon_2$};
    \draw[thick,red!70!black] (-1.514,-0.85) -- (1.514,-0.85) node[right,font=\small] {$\varepsilon_3$};
    \node[font=\small] at (0,-4.0) {(a) \ $\Psi_0=\sum_n c_n\Phi_n$};
  \end{scope}
  \draw[->,very thick,gray] (3.6,-1.4) -- node[above,font=\small,align=center]{slow\\ deformation} (5.3,-1.4);
  \begin{scope}[xshift=6.0cm]
    \draw[->] (-0.3,0) -- (9.6,0) node[below] {$x$};
    \draw[->] (0,-3.3) -- (0,1.0) node[left] {$\tilde U(x)$};
    \draw[very thick,black!75,domain=0.2:9.2,samples=400]
       plot (\x,{-3.0*exp(-5*(\x-1.8)^2)-2.3*exp(-5*(\x-4.6)^2)-1.6*exp(-5*(\x-7.4)^2)});
    \draw[thick,red!70!black] (1.551,-2.20) -- (2.049,-2.20) node[right,font=\small] {$\tilde\varepsilon_1$};
    \draw[thick,red!70!black] (4.319,-1.55) -- (4.881,-1.55) node[right,font=\small] {$\tilde\varepsilon_2$};
    \draw[thick,red!70!black] (7.077,-0.95) -- (7.723,-0.95) node[right,font=\small] {$\tilde\varepsilon_3$};
    \foreach \X/\c in {1.8/1.0,4.6/0.7,7.4/0.45}{
      \draw[blue!70!black,thick,domain=\X-0.6:\X+0.6,samples=40] plot (\x,{0.05+\c*0.8*exp(-14*(\x-\X)^2)});
    }
    \node[font=\small,blue!70!black] at (1.8,1.0) {$|c_1|^2$};
    \node[font=\small,blue!70!black] at (4.6,0.78) {$|c_2|^2$};
    \node[font=\small,blue!70!black] at (7.4,0.58) {$|c_3|^2$};
    \foreach \X/\l in {1.8/X_1,4.6/X_2,7.4/X_3}{\draw (\X,0.07)--(\X,-0.07);}
    \node[font=\small] at (1.8,-3.3) {$X_1$};
    \node[font=\small] at (4.6,-3.3) {$X_2$};
    \node[font=\small] at (7.4,-3.3) {$X_3$};
    \foreach \X in {1.8,4.6,7.4}{\draw[gray,dotted] (\X,-3.05) -- (\X,0);}
    \node[font=\small] at (4.6,-4.0) {(b) \ $\tilde\Psi_0=\sum_n c_ne^{i\delta_n}\chi_n(x-X_n)$};
  \end{scope}
\end{tikzpicture}
\caption{The separation variant (see the Remark at the end of Sec.~\ref{sec:energy-bound}). (a) A superposition of the bound states $\Phi_n$ of $U(x)$. (b) The potential is slowly deformed into a row of narrow, well-separated wells; the $n$-th level ends up alone in the $n$-th well, so a position measurement tells the level. The curves above the axis show $|\tilde\Psi_0|^2$.}
\label{fig:adiabatic}
\end{figure}
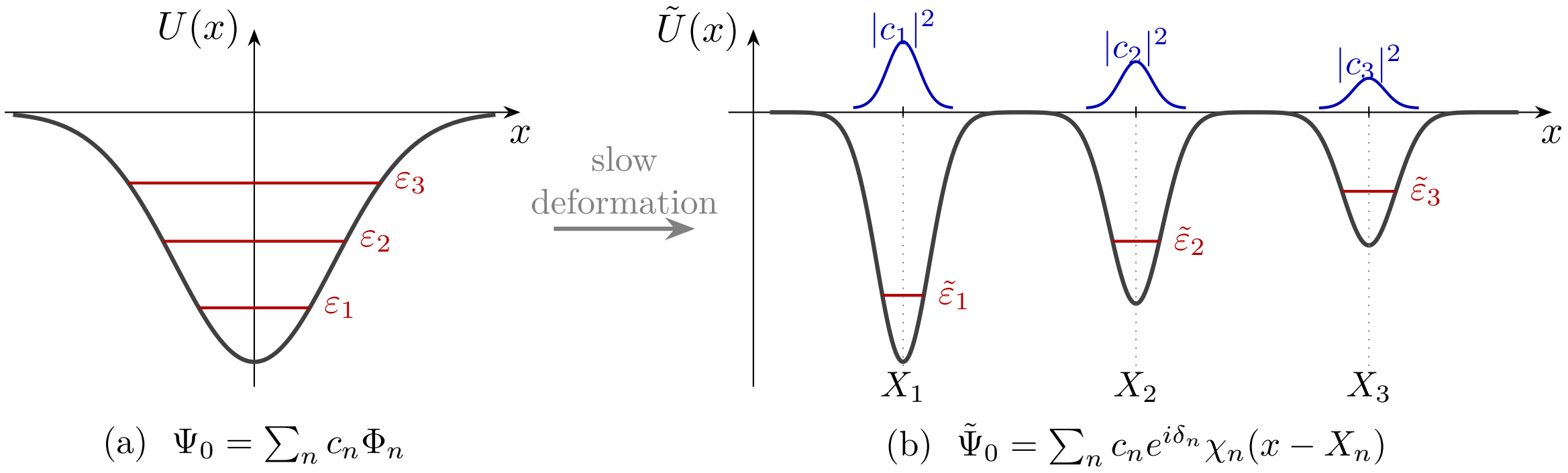

\begin{remark}[A curious variant: separating the levels in space]
Instead of letting the levels escape one by one, one can also slowly deform $U(x)$ into a row of narrow, well-separated wells at positions $X_1<X_2<X_3<\dots$, arranged so that the $n$-th level of the new potential is the lowest level of the $n$-th well (Fig.~\ref{fig:adiabatic}). Since levels in one dimension never cross, the adiabatic theorem gives
\begin{equation}\label{eq:separated}
\tilde\Psi_0(x)=\sum_nc_n\,e^{i\delta_n}\chi_n(x-X_n),
\end{equation}
where $\chi_n(x-X_n)$ is the lowest state of the $n$-th well. These functions do not overlap, so
\begin{equation}\label{eq:sep-density}
|\tilde\Psi_0(x)|^2=\sum_n|c_n|^2\,|\chi_n(x-X_n)|^2 ,
\end{equation}
and a simple position measurement finds the particle in the $n$-th well with probability $|c_n|^2$. Here the levels are separated in space rather than in time. This variant is even closer to Bell's idea, since the last step is a bare position measurement. Its drawback is that the reading, ``well $n$,'' is only a label; to turn it into an energy one needs an extra calibration rule. In the ATOF experiment the reading is an energy from the start.
\end{remark}

\subsection{The energy operator}\label{sec:energy-operator}

We have shown that the probability density for the energy is $|\braket{E,\sigma}{\Psi_0}|^2$ in the continuous spectrum (Sec.~\ref{sec:energy-scatt}), and that the probability is $|\braket{\Phi_n}{\Psi_0}|^2$ for the discrete spectrum (Sec.~\ref{sec:energy-bound}). With these results we can compute the average of the $N$-th power of the energy, $N=0,1,2,3,\dots$:
\begin{equation}\label{eq:EN1}
\avg{E^N}=\sum_n\varepsilon_n^N\left|\int\Phi_n^*(x')\Psi_0(x')\,\dd x'\right|^2
+\sum_{\sigma=\pm}\int_0^\infty\varepsilon^N\left|\int\Phi^{(\sigma)*}_\varepsilon(x')\Psi_0(x')\,\dd x'\right|^2\dd\varepsilon .
\end{equation}
We write each squared modulus as a product of an amplitude and its complex conjugate, and use $\varepsilon_n^N\Phi_n=\hat H^N\Phi_n$ and $\varepsilon^N\Phi^{(\sigma)}_\varepsilon=\hat H^N\Phi^{(\sigma)}_\varepsilon$:
\begin{align}
\avg{E^N}={}&\sum_n\int \dd x'\,\Psi_0^*(x')\Phi_n(x')\int \dd x''\left(\hat H^N\Phi_n(x'')\right)^*\Psi_0(x'')\nonumber\\
&+\sum_{\sigma=\pm}\int_0^\infty \dd\varepsilon\int \dd x'\,\Psi_0^*(x')\Phi^{(\sigma)}_\varepsilon(x')\int \dd x''\left(\hat H^N\Phi^{(\sigma)}_\varepsilon(x'')\right)^*\Psi_0(x''). \label{eq:EN2}
\end{align}
Next we use that $\hat H$ is Hermitian, so that
\[
\int \dd x''\left(\hat H^N\Phi_n(x'')\right)^*\Psi_0(x'')=\int \dd x''\,\Phi_n^*(x'')\,\hat H^N\Psi_0(x''),
\]
and the same for the continuum states. Finally we use the completeness relation, which holds because $\hat H$ is Hermitian:
\begin{equation}\label{eq:completeness}
\sum_n\Phi_n(x')\Phi_n^*(x'')+\sum_{\sigma=\pm}\int_0^\infty\Phi^{(\sigma)}_\varepsilon(x')\Phi^{(\sigma)*}_\varepsilon(x'')\,\dd\varepsilon=\delta(x'-x'') .
\end{equation}
This gives
\begin{equation}\label{eq:EN}
\avg{E^N}=\int\Psi_0^*(x)\,\hat H^N\,\Psi_0(x)\,\dd x .
\end{equation}
In the special case $N=1$,
\begin{equation}\label{eq:E1}
\avg E=\int\Psi_0^*(x)\,\hat H\,\Psi_0(x)\,\dd x .
\end{equation}
Therefore \emph{the operator of the energy is the Hamiltonian} $\hat H$. This is now a result. It holds for every moment, not only for the average, and so the whole distribution of the energy is determined by $\hat H$.

The same statement can be written in a form that shows directly why the generator of the motion is the operator of energy. Multiply Eq.~\eqref{eq:EN} by $(-is/\hbar)^N/N!$ and sum over $N$. This gives
\begin{equation}\label{eq:charfun}
\avg{e^{-iEs/\hbar}}=\int\Psi_0^*(x)\,e^{-i\hat Hs/\hbar}\Psi_0(x)\,\dd x=\braket{\Psi(0)}{\Psi(s)} .
\end{equation}
The left-hand side is the characteristic function of the measured energy distribution. The right-hand side is the overlap of the state with itself after it has evolved for the time $s$ under the Schr\"odinger equation. The energy distribution is thus fixed by the time evolution, and by nothing else.

\subsubsection*{The possible results and the eigenstate rule}

The energy distribution is concentrated on the eigenvalues of $\hat H$: on the discrete values $\varepsilon_n$ and on the continuum $\varepsilon>0$. So the possible results of the energy measurement are the eigenvalues of $\hat H$.

The rule that is usually the most puzzling is that a system in an eigenstate of the operator has a definite value, equal to the eigenvalue. In our approach it has a plain meaning: every run of the experiment gives the same result. We saw this directly for bound states in Sec.~\ref{sec:energy-bound}, part (vii). Now we show that it happens \emph{if and only if} the state is an eigenstate of $\hat H$. The variance of the energy follows from Eq.~\eqref{eq:EN} with $N=1$ and $N=2$:
\begin{equation}\label{eq:variance}
\avg{E^2}-\avg E^2=\int\Psi_0^*\,(\hat H-\avg E)^2\,\Psi_0\,\dd x=\int\big|(\hat H-\avg E)\Psi_0\big|^2\,\dd x ,
\end{equation}
where in the last step we used once more that $\hat H$ is Hermitian. The variance vanishes, so that every run gives the same energy, if and only if $(\hat H-\avg E)\Psi_0=0$, that is, if and only if $\Psi_0$ is an eigenstate of $\hat H$. The definite energy is then the eigenvalue. Since $\Psi_0$ must be normalizable, such states are the bound states $\Phi_n$. A state in the continuum can have an energy spread as small as we like, by taking a long wave packet, but never exactly zero.

\subsubsection*{Summary}

From the operational definitions of energy, the Schr\"odinger equation, Born's rule for position, and Axiom~\ref{ax:adiab} for bound states, we have derived the standard rules for the energy:
\begin{itemize}
\item the probability density $|\braket{E,\sigma}{\Psi_0}|^2$ in the continuum, and the probabilities $|\braket{\Phi_n}{\Psi_0}|^2$ for the bound states;
\item the energy operator $\hat H$, Eq.~\eqref{eq:E1}, and every moment, Eq.~\eqref{eq:EN};
\item the eigenvalues of $\hat H$ as the possible results;
\item the rule that a state has a definite energy if and only if it is an eigenstate of $\hat H$, the definite energy being the eigenvalue.
\end{itemize}
In the usual presentation all of these are postulates. Here the only operator that appears is the generator of the motion, and its role as the energy observable follows from the dynamics. All of this rests on measurements of position.

\section{Spin and orbital angular momentum}\label{sec:spin}

In this section we use Stern--Gerlach Gedanken experiments~\cite{SternGerlach} to give operational definitions of spin and of orbital angular momentum. Again, the only thing that is measured is a position: the position at which the particle hits a screen.

\subsection{Assumptions}\label{sec:spin-assump}

As for momentum and energy, we first state clearly what we assume. We consider a \emph{neutral} particle, such as a neutron or a silver atom, whose wave function has two components (a spinor).

\begin{axiom}[Pauli equation for a neutral particle and Born's rule for position]\label{ax:pauli}
A neutral particle (total charge $q=0$) of mass $M$, with a two-component wave function $\Psi(\mathbf r,t)$, in a magnetic field $\mathbf B(\mathbf r)$, obeys the Pauli equation
\begin{equation}\label{eq:H-spin}
i\hbar\,\frac{\partial\Psi}{\partial t}=\hat H\Psi,\qquad
\hat H=-\frac{\hbar^2}{2M}\nabla^2-\mu\left(B_x\sigma_x+B_y\sigma_y+B_z\sigma_z\right),
\end{equation}
where $\mu$ is a constant with the dimension of a magnetic moment and $\sigma_x,\sigma_y,\sigma_z$ are the Pauli matrices. The probability density to find the particle at $\mathbf r$ is
\begin{equation}\label{eq:born-spinor}
\rho(\mathbf r,t)=\Psi^\dagger\Psi=|\Psi_1(\mathbf r,t)|^2+|\Psi_2(\mathbf r,t)|^2 ,
\end{equation}
where $\Psi_1$ and $\Psi_2$ are the two components of $\Psi$.
\end{axiom}

Why is there no vector potential $\mathbf A$ in Eq.~\eqref{eq:H-spin}? For a particle of charge $q$ the kinetic energy in the Pauli equation is $(\hat{\mathbf p}-q\mathbf A)^2/2M$. For a neutral particle $q=0$, so the vector potential drops out, and the kinetic energy is simply $-\hbar^2\nabla^2/2M$. The magnetic field then acts on the particle only through its magnetic moment, the second term in $\hat H$. This is also why Stern--Gerlach experiments are done with neutral atoms, as in the original experiment with silver atoms~\cite{SternGerlach}. For a charged particle, such as a free electron, the Lorentz force would be much larger than the force on the magnetic moment, and it would blur the splitting, as Bohr and Pauli pointed out~\cite{MottMassey}.

The Pauli matrices
\[
\sigma_x=\begin{pmatrix}0&1\\1&0\end{pmatrix},\qquad
\sigma_y=\begin{pmatrix}0&-i\\i&0\end{pmatrix},\qquad
\sigma_z=\begin{pmatrix}1&0\\0&-1\end{pmatrix}
\]
enter here simply as the form of the coupling in the Pauli equation. In the usual notation the coupling is written $-\gamma\,\mathbf B\cdot\hat{\mathbf S}$, where $\gamma$ is the gyromagnetic ratio. We do not use this form, and we do not give the Pauli matrices any meaning as ``spin operators''. That meaning will be derived.

Axiom~\ref{ax:pauli} contains our only assumptions. Below we describe the Gedanken experiment, give the operational definition of spin, and derive its rules.

\subsection{The Stern--Gerlach Gedanken experiment}\label{sec:SG-setup}

\begin{figure}[t]
\centering
\begin{tikzpicture}[>=Stealth,scale=1.0]
  \draw[->] (-1.3,-2.6) -- (-1.3,-1.8) node[above,font=\small] {$z$};
  \draw[->] (-1.3,-2.6) -- (-0.5,-2.6) node[right,font=\small] {$y$};
  \fill[gray!60] (-1.0,-0.25) rectangle (-0.4,0.25);
  \node[font=\small,align=center] at (-0.7,0.65) {source};
  \fill[gray!35] (0.6,1.9) -- (3.6,1.9) -- (3.6,1.1) -- (2.1,0.45) -- (0.6,1.1) -- cycle;
  \draw (0.6,1.9) -- (3.6,1.9) -- (3.6,1.1) -- (2.1,0.45) -- (0.6,1.1) -- cycle;
  \fill[gray!35] (0.6,-1.9) rectangle (3.6,-0.8);
  \draw (0.6,-1.9) rectangle (3.6,-0.8);
  \node[font=\small] at (2.1,1.55) {N};
  \node[font=\small] at (2.1,-1.35) {S};
  \node[font=\small,orange!80!black] at (2.1,2.25) {field $B_z=B_0+Gz$};
  \draw[thick,blue!70!black] (-0.4,0) -- (0.6,0);
  \draw[thick,blue!70!black] (0.6,0) .. controls (2.1,0) and (3.0,0.18) .. (3.6,0.32) -- (8.6,1.55);
  \draw[thick,red!70!black] (0.6,0) .. controls (2.1,0) and (3.0,-0.18) .. (3.6,-0.32) -- (8.6,-1.55);
  \draw[dashed,gray] (3.6,0) -- (8.6,0);
  \fill[green!25] (8.6,-2.2) rectangle (8.85,2.2);
  \draw (8.6,-2.2) rectangle (8.85,2.2);
  \node[font=\small] at (8.72,2.5) {screen};
  \fill[blue!70!black] (8.6,1.55) circle (0.08);
  \fill[red!70!black] (8.6,-1.55) circle (0.08);
  \node[font=\small,blue!70!black,anchor=west] at (8.9,1.55) {$z_+=+z_c$};
  \node[font=\small,red!70!black,anchor=west] at (8.9,-1.55) {$z_-=-z_c$};
  \draw[decorate,decoration={brace,mirror,amplitude=5pt}] (0.6,-2.05) -- node[below=5pt,font=\small]{$\ell$: time $\tau\simeq\ell/v_y$} (3.6,-2.05);
  \draw[decorate,decoration={brace,mirror,amplitude=5pt}] (3.6,-2.05) -- node[below=5pt,font=\small]{$d$: time $T\simeq d/v_y$} (8.6,-2.05);
\end{tikzpicture}
\caption{Stern--Gerlach Gedanken experiment. A narrow beam moves along $y$ with velocity $v_y$. For a time $\tau\simeq\ell/v_y$ it crosses an inhomogeneous magnetic field with $B_z=B_0+Gz$. Afterwards it flies freely for a time $T\simeq d/v_y$ and is detected on a screen at time $t=\tau+T$, where we measure $z$. For a spin-$\tfrac12$ particle the beam splits into two branches centred at $z_\pm=\pm z_c$, with $z_c$ given by Eq.~\eqref{eq:zeta-quantum}.}
\label{fig:SG}
\end{figure}
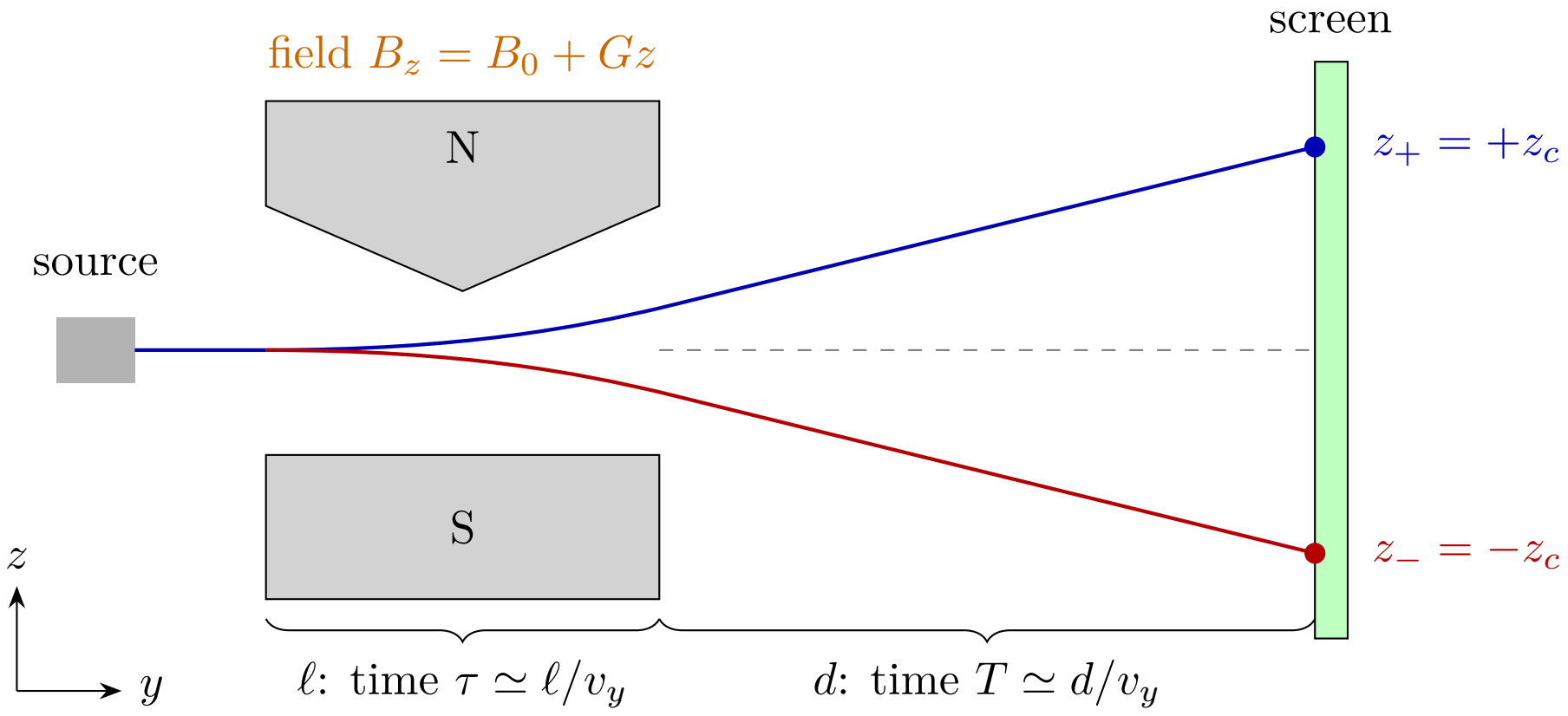

The set-up is shown in Fig.~\ref{fig:SG}. A narrow beam of neutral particles, obeying Axiom~\ref{ax:pauli}, moves along the $y$ axis with velocity $v_y$. We treat the motion along $y$ classically: it only sets the clock. The beam crosses a magnet of length $\ell$, which takes a time $\tau\simeq\ell/v_y$. It then flies freely over a distance $d$, which takes a time $T\simeq d/v_y$. At time $t=\tau+T$ the particle hits a screen, and we measure its coordinate $z$. In other words, we apply a magnetic pulse of duration $\tau$ and measure the position at a prescribed later time.

For the field we choose the simple model
\begin{equation}\label{eq:Bfield}
\mathbf B=-Gx\,\mathbf e_x+(B_0+Gz)\,\mathbf e_z ,
\end{equation}
which satisfies both $\nabla\cdot\mathbf B=0$ and $\nabla\times\mathbf B=0$, as a field in empty space must. Here $B_0$ is a uniform (bias) field, and $G=\partial B_z/\partial z$ is the gradient of the field. We denote it by $G$, for ``gradient'', rather than by a letter $B$, because it is not a magnetic field: it is a field per unit length, measured in tesla per metre. Accordingly, $\mu B_0$ is an energy, while $\mu G$ is a force.

\subsection{Classical motion and the operational definition of spin}\label{sec:SG-classical}

Before the quantum calculation, consider a classical particle with magnetic moment $\boldsymbol\mu$ in the field~\eqref{eq:Bfield}. Its potential energy is $-\boldsymbol\mu\cdot\mathbf B$, so the force along $z$ is $F_z=\mu_z\,\partial B_z/\partial z=\mu_zG$, where $\mu_z$ is the component of the magnetic moment along $z$. (The force along $x$, of order $\mu_xG$, only moves the particle sideways; the screen records $z$ whatever $x$ is.) Let the particle start at $z=0$ with no velocity along $z$. During the pulse the force is constant, so at the exit of the magnet the particle is at $z=\mu_zG\tau^2/2M$ and moves with the velocity $\mu_zG\tau/M$. During the free flight this velocity stays constant, and the particle moves by a further $\mu_zG\tau T/M$. Altogether, the particle reaches the screen at the height
\begin{equation}\label{eq:z-classical}
z=\mu_z\,\frac{G}{M}\,\tau\left(T+\frac\tau2\right).
\end{equation}
In classical physics $\mu_z$ may take any value between $-\mu$ and $+\mu$, depending on the orientation of the magnetic moment. So $z$ may take any value in a continuous range.

Turning Eq.~\eqref{eq:z-classical} around, a particle detected at height $z$ has, as read by the apparatus, the magnetic moment $\mu_z^{\rm read}=Mz/[G\tau(T+\tau/2)]$. In classical physics a magnetic moment is connected with an angular momentum by $\boldsymbol\mu=\gamma\mathbf S$. This motivates:

\begin{axiom}[Operational definition of spin]\label{ax:spin}
In the Stern--Gerlach experiment of Fig.~\ref{fig:SG}, if the particle is detected at height $z$, its spin component along $z$ is defined as
\begin{equation}\label{eq:Sdef}
S_z^{\rm read}=\frac{\mu_z^{\rm read}}{\gamma}=\frac{Mz}{\gamma G\tau(T+\tau/2)} .
\end{equation}
\end{axiom}
Thus the position measurement $z$ determines $S_z$. As for momentum and energy, the definition is inspired by classical physics, but classical physics is used only as an inspiration. We now find, from the Pauli equation alone, the probability distribution of $z$, and hence of $S_z$.

\subsection{Spin one-half in the Stern--Gerlach field}

The initial state is
\begin{equation}\label{eq:spin-init}
\Psi_0(\mathbf r)=\psi_0(\mathbf r)\begin{pmatrix}c_+\\c_-\end{pmatrix},\qquad |c_+|^2+|c_-|^2=1 .
\end{equation}

With the field~\eqref{eq:Bfield}, $B_y=0$, and the interaction term is
\begin{equation}\label{eq:Hint}
\hat H_{\rm int}=-\mu(B_0+Gz)\,\sigma_z+\mu Gx\,\sigma_x .
\end{equation}
We assume a narrow beam around $x=0$, a sufficiently strong bias field, and a controlled switching of the field, so that during the interaction $|Gx|\ll|B_0+Gz|$. Then the $\sigma_x$ term can be neglected. (Physically, the $x$ component of the field only tilts the total field by the small angle $Gx/B_0$, so its effect is of order $Gx/B_0$.) Thus
\begin{equation}\label{eq:Hint-approx}
\hat H_{\rm int}\approx-\mu(B_0+Gz)\,\sigma_z ,
\qquad
i\hbar\,\partial_t\Psi=\left[-\frac{\hbar^2}{2M}\partial_z^2-\mu(B_0+Gz)\,\sigma_z\right]\Psi .
\end{equation}
(After this approximation, the Hamiltonian is a sum of three parts, one for each coordinate. For an initial packet of the form $\psi_0(x)\,\psi_0(y)\,\psi_0(z)$, each factor evolves on its own. The motion along $x$ is free and does not affect the result, since the screen records $z$ whatever $x$ is, and integrating $|\psi|^2$ over $x$ gives one. The motion along $y$ only sets the times $\tau$ and $T$; we assume a beam with a well-defined speed $v_y$, so that these times are sharp. We therefore keep only the motion along $z$.)

We write the wave function explicitly as a column vector,
\begin{equation}\label{eq:spinor-comp}
\Psi(\mathbf r,t)=\begin{pmatrix}c_+\,\psi_+(\mathbf r,t)\\ c_-\,\psi_-(\mathbf r,t)\end{pmatrix},
\qquad \psi_\pm(\mathbf r,0)=\psi_0(\mathbf r),
\end{equation}
which agrees with the initial state~\eqref{eq:spin-init}. We substitute this into Eq.~\eqref{eq:Hint-approx}. The matrix $\sigma_z$ multiplies the upper component by $+1$ and the lower one by $-1$, and the constants $c_\pm$ cancel. We obtain two separate equations:
\begin{align}
i\hbar\,\partial_t\psi_+&=\Big[-\frac{\hbar^2}{2M}\partial_z^2-\mu B_0-\mu Gz\Big]\psi_+ ,\label{eq:psi-plus}\\
i\hbar\,\partial_t\psi_-&=\Big[-\frac{\hbar^2}{2M}\partial_z^2+\mu B_0+\mu Gz\Big]\psi_- .\label{eq:psi-minus}
\end{align}
The two components do not mix: each obeys its own scalar Schr\"odinger equation. Moreover, Eq.~\eqref{eq:psi-minus} is just Eq.~\eqref{eq:psi-plus} with $\mu$ replaced by $-\mu$, that is, with the magnetic field reversed. We therefore solve only Eq.~\eqref{eq:psi-plus}, and drop the index $+$ until the end. We write it as
\begin{equation}\label{eq:eta-eq}
i\hbar\,\partial_t\psi=\Big[-\frac{\hbar^2}{2M}\partial_z^2+V(z)\Big]\psi ,\qquad V(z)=-\mu B_0-\mu Gz .
\end{equation}
The solution for $\psi_-$ will then follow by replacing $\mu$ with $-\mu$.

The component $\psi$ moves in a linear potential, that is, under a constant force
\begin{equation}\label{eq:force}
F=-\frac{\partial V}{\partial z}=\mu G .
\end{equation}

\subsection{The wave function at the screen}\label{sec:SG-solution}

We now solve Eq.~\eqref{eq:eta-eq} during the magnetic pulse, $0<t<\tau$, and then follow the free flight, $\tau<t<\tau+T$. The force $F=\mu G$ is constant during the pulse. In position space a linear potential leads to Airy functions. In momentum space, however, it leads to a first-order equation, which can be solved directly. We therefore use the Fourier transform of Sec.~\ref{sec:momentum}, Eq.~\eqref{eq:fourier-def}, now in the variable $z$:
\begin{equation}\label{eq:SG-fourier}
\psi(z,t)=\frac{1}{\sqrt{2\pi\hbar}}\int\varphi(p,t)\,e^{ipz/\hbar}\,\dd p,
\qquad
\varphi(p,t)=\frac{1}{\sqrt{2\pi\hbar}}\int\psi(z,t)\,e^{-ipz/\hbar}\,\dd z .
\end{equation}
As before, $p$ is only a variable of integration. At $t=0$ we have $\varphi(p,0)=\varphi_0(p)$, the Fourier transform of the initial packet $\psi_0(z)$.

\subsubsection*{Step 1: the equation in momentum space}

We need two rules. First, as in Sec.~\ref{sec:momentum}, the kinetic term $-(\hbar^2/2M)\,\partial_z^2\psi$ corresponds to $(p^2/2M)\,\varphi$. Second, multiplying $\psi$ by $z$ corresponds to $i\hbar\,\partial\varphi/\partial p$. To see this, differentiate the second formula~\eqref{eq:SG-fourier} with respect to $p$: the exponential brings down the factor $-iz/\hbar$, so that
\[
i\hbar\,\frac{\partial\varphi}{\partial p}=\frac{1}{\sqrt{2\pi\hbar}}\int z\,\psi(z,t)\,e^{-ipz/\hbar}\,\dd z .
\]
With $V(z)=-\mu B_0-Fz$, Eq.~\eqref{eq:eta-eq} therefore becomes
\[
i\hbar\,\frac{\partial\varphi}{\partial t}=\left(\frac{p^2}{2M}-\mu B_0\right)\varphi-i\hbar F\,\frac{\partial\varphi}{\partial p},
\]
or
\begin{equation}\label{eq:mom-eq}
\frac{\partial\varphi}{\partial t}+F\,\frac{\partial\varphi}{\partial p}=-\frac{i}{\hbar}\left(\frac{p^2}{2M}-\mu B_0\right)\varphi .
\end{equation}

\subsubsection*{Step 2: a change of variables}

Equation~\eqref{eq:mom-eq} contains only first derivatives, and it becomes much simpler in new variables. Instead of $p$ and $t$ we use
\begin{equation}\label{eq:newvars}
p'=p-Ft\qquad\text{and}\qquad t .
\end{equation}
At $t=0$ the two momenta coincide, $p'=p$. Let $g(p',t)=\varphi(p'+Ft,t)$ be the function $\varphi$ written in the new variables. By the chain rule, at fixed $p'$,
\[
\frac{\partial g}{\partial t}=\frac{\partial\varphi}{\partial t}+F\,\frac{\partial\varphi}{\partial p},
\]
which is exactly the left-hand side of Eq.~\eqref{eq:mom-eq}. In the new variables, Eq.~\eqref{eq:mom-eq} therefore reads
\begin{equation}\label{eq:g-eq}
\frac{\partial g}{\partial t}=-\frac{i}{\hbar}\left[\frac{(p'+Ft)^2}{2M}-\mu B_0\right]g .
\end{equation}
The derivative with respect to the momentum has disappeared. For each $p'$ this is an ordinary differential equation in $t$, with the initial value $g(p',0)=\varphi_0(p')$. Its solution is
\begin{align*}
g(p',t)&=\varphi_0(p')\exp\left\{-\frac{i}{\hbar}\int_0^t\left[\frac{(p'+Ft')^2}{2M}-\mu B_0\right]\dd t'\right\}\\
&=\varphi_0(p')\exp\left\{-\frac{i}{\hbar}\left[\frac{1}{2M}\left(p'^2t+p'Ft^2+\frac{F^2t^3}{3}\right)-\mu B_0t\right]\right\}.
\end{align*}

\subsubsection*{Step 3: back to the old variables}

We now return to $p$ and $t$, with $p'=p-Ft$. Expanding the powers of $p-Ft$ in the exponent, we find, during the pulse,
\begin{equation}\label{eq:mom-sol}
\varphi(p,t)=\varphi_0(p-Ft)\exp\left\{-\frac{i}{\hbar}\left[\frac{1}{2M}\left(p^2t-pFt^2+\frac{F^2t^3}{3}\right)-\mu B_0t\right]\right\}.
\end{equation}
The meaning is simple. The probability density in momentum, $|\varphi(p,t)|^2=|\varphi_0(p-Ft)|^2$, keeps its shape and is shifted by $Ft$, as in Newton's second law. Only the phase changes.

After the pulse the field is switched off, so in Eq.~\eqref{eq:mom-eq} we set $F=0$ and drop the term $\mu B_0$. Each momentum component then only acquires the free phase, $\varphi(p,\tau+T)=\varphi(p,\tau)\,e^{-ip^2T/2M\hbar}$. With Eq.~\eqref{eq:mom-sol} at $t=\tau$, we obtain, at the screen,
\begin{equation}\label{eq:mom-screen}
\varphi(p,\tau+T)=\varphi_0(p-F\tau)\exp\left\{-\frac{i}{\hbar}\left[\frac{p^2(\tau+T)}{2M}-\frac{pF\tau^2}{2M}+\frac{F^2\tau^3}{6M}-\mu B_0\tau\right]\right\}.
\end{equation}

\subsubsection*{Step 4: back to position}

We return to position with the first formula~\eqref{eq:SG-fourier} at $t=\tau+T$:
\[
\psi(z,\tau+T)=\frac{1}{\sqrt{2\pi\hbar}}\int\varphi(p,\tau+T)\,e^{ipz/\hbar}\,\dd p .
\]
Since $\varphi_0$ depends on $p-F\tau$, we change the variable of integration to $p'=p-F\tau$, the momentum at $t=0$, as in Eq.~\eqref{eq:newvars}. We insert Eq.~\eqref{eq:mom-screen} with $p=p'+F\tau$ and collect the terms in the exponent by powers of $p'$. The term in $p'^2$ is $p'^2(\tau+T)/2M$, and the term linear in $p'$ is $p'(z_c-z)$, where
\begin{equation}\label{eq:zeta-quantum}
z_c=\frac{F\tau^2}{2M}+\frac{F\tau T}{M}=\frac{F\tau}{M}\left(T+\frac\tau2\right)=\mu\frac{G}{M}\tau\left(T+\frac\tau2\right).
\end{equation}
The remaining terms do not depend on $p'$. We obtain
\[
\psi(z,\tau+T)=e^{i\Theta(z)}\,\frac{1}{\sqrt{2\pi\hbar}}\int\varphi_0(p')\,\exp\left\{\frac{i}{\hbar}\left[p'(z-z_c)-\frac{p'^2(\tau+T)}{2M}\right]\right\}\dd p' ,
\]
with the phase
\begin{equation}\label{eq:Theta}
\Theta(z)=\frac1\hbar\left[F\tau z-\frac{F^2\tau^3}{6M}-\frac{F^2\tau^2T}{2M}+\mu B_0\tau\right].
\end{equation}
The remaining integral is exactly the free evolution of the initial packet for the time $\tau+T$, as in Eqs.~\eqref{eq:b-sol} and~\eqref{eq:psi-fourier} of Sec.~\ref{sec:momentum}, evaluated at the point $z-z_c$. We call
\[
\psi_{\rm free}(z,t)=\frac{1}{\sqrt{2\pi\hbar}}\int\varphi_0(p)\,e^{i(pz-p^2t/2M)/\hbar}\,\dd p
\]
the packet that would have evolved without any field. Then
\begin{equation}\label{eq:psi-final}
\psi(z,\tau+T)=e^{i\Theta(z)}\,\psi_{\rm free}(z-z_c,\tau+T).
\end{equation}
This is an exact result: no approximation was made after Eq.~\eqref{eq:Hint-approx}, and no special functions were needed.

The shift $z_c$ is exactly the classical deflection~\eqref{eq:z-classical} with $\mu_z=\mu$: the centre of the packet follows the classical motion, while the quantum calculation also gives the shape of the distribution around it. Note that $z_c$ is the position of the centre of the packet, not the position of every single detection. Since $|e^{i\Theta}|=1$,
\begin{equation}\label{eq:rho-final-eta}
|\psi(z,\tau+T)|^2=|\psi_{\rm free}(z-z_c,\tau+T)|^2 .
\end{equation}

\emph{Both components.} We now restore the index. For $\psi_-$ we replace $\mu$ by $-\mu$: the force and the shift change sign. So the upper component is shifted to $z_+=+z_c$ and the lower one to $z_-=-z_c$, where $z_c=\mu(G/M)\,\tau(T+\tau/2)$ is the shift~\eqref{eq:zeta-quantum}, and
\begin{equation}\label{eq:both-branches}
|\psi_\pm(z,\tau+T)|^2=|\psi_{\rm free}(z\mp z_c,\tau+T)|^2 .
\end{equation}
The phases $\Theta_\pm$ follow from Eq.~\eqref{eq:Theta} in the same way; they are written out in Eq.~\eqref{eq:Theta-pm} below.

\subsection{Derivation of the rules for spin}

The two branches are centred at $z_\pm=\pm z_c$, Eq.~\eqref{eq:zeta-quantum}. The final spinor at time $\tau+T$ is
\begin{equation}\label{eq:final-spinor}
\Psi(z)=\begin{pmatrix}c_+\,e^{i\Theta_+}\,\psi_{\rm free}(z-z_c,\tau+T)\\[3pt] c_-\,e^{i\Theta_-}\,\psi_{\rm free}(z+z_c,\tau+T)\end{pmatrix}.
\end{equation}
The phases follow from Eq.~\eqref{eq:Theta} with $\mu$ replaced by $\pm\mu$, so that $F=\pm\mu G$:
\begin{equation}\label{eq:Theta-pm}
\Theta_\pm(z)=\frac1\hbar\left[\pm\mu G\tau z-\frac{\mu^2G^2\tau^3}{6M}-\frac{\mu^2G^2\tau^2T}{2M}\pm\mu B_0\tau\right].
\end{equation}
In quantum mechanics, therefore, only two discrete positions are left for the branches, $z=\pm z_c$, instead of the continuous range of classical physics, Sec.~\ref{sec:SG-classical}. This is a consequence of the dynamics of the Pauli equation: each of the two components of the spinor feels a definite force, $+\mu G$ or $-\mu G$.

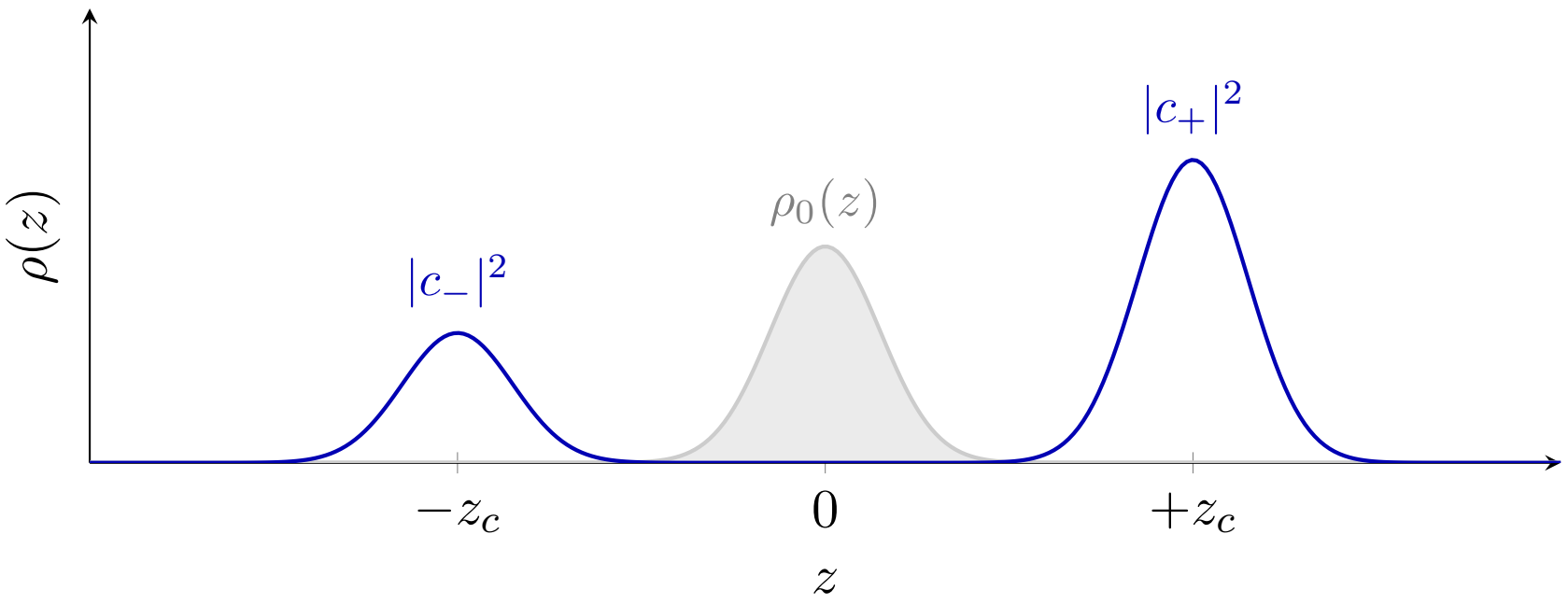
\begin{figure}[t]
\centering
\begin{tikzpicture}
\begin{axis}[
  width=0.75\textwidth, height=4.8cm,
  xlabel={$z$}, ylabel={$\rho(z)$},
  xmin=-4, xmax=4, ymin=0, ymax=1.05,
  xtick={-2,0,2}, xticklabels={$-z_c$,$0$,$+z_c$},
  ytick=\empty, axis lines=left,
  every axis plot/.append style={thick,samples=300}
]
\addplot[black!20,fill=black!8,domain=-4:4] {0.5*exp(-(x)^2/0.18)} \closedcycle;
\addplot[blue!70!black,domain=-4:4] {0.7*exp(-(x-2)^2/0.18)+0.3*exp(-(x+2)^2/0.18)};
\node[font=\small,blue!70!black] at (axis cs:2,0.82) {$|c_+|^2$};
\node[font=\small,blue!70!black] at (axis cs:-2,0.42) {$|c_-|^2$};
\node[font=\small,black!50] at (axis cs:0,0.6) {$\rho_0(z)$};
\end{axis}
\end{tikzpicture}
\caption{Density on the screen, Eq.~\eqref{eq:rho-screen}, for $|c_+|^2=0.7$ and $|c_-|^2=0.3$. The grey curve is the density $\rho_0(z)$ without any field. With the field, two copies of $\rho_0$ appear, centred at $\pm z_c$ and weighted by $|c_\pm|^2$.}
\label{fig:SG-screen}
\end{figure}

Let $\rho_0(z)=|\psi_{\rm free}(z,\tau+T)|^2$ be the density the particle would have without any field. Born's rule for position, Eq.~\eqref{eq:born-spinor}, gives the density on the screen as the sum of the squared moduli of both components:
\begin{equation}\label{eq:rho-screen}
\rho(z)=|c_+|^2\,\rho_0(z-z_c)+|c_-|^2\,\rho_0(z+z_c).
\end{equation}
There are no interference terms, because the two contributions sit in different components of the spinor. This density is shown in Fig.~\ref{fig:SG-screen}.

We choose the apparatus so that the width of $\rho_0$ is much smaller than the separation $2z_c$ of the two branches. The probability to find the particle in the upper half of the screen, $z>0$, is then
\begin{equation}\label{eq:rhoS-delta}
P_+=\int_0^\infty\rho(z)\,\dd z=|c_+|^2\int_0^\infty\rho_0(z-z_c)\,\dd z+|c_-|^2\int_0^\infty\rho_0(z+z_c)\,\dd z\simeq|c_+|^2 .
\end{equation}
Indeed, the first peak lies almost entirely above $z=0$ and the second almost entirely below it. Since $\int\rho_0\,\dd z=1$, the first integral is close to one and the second close to zero. In the same way, the probability to find the particle in the lower half, $z<0$, is $P_-\simeq|c_-|^2$.

We say that the spin is \emph{up} when the particle is found in the upper half of the screen, and \emph{down} when it is found in the lower half. By the definition~\eqref{eq:Sdef}, a particle found near $z=\pm z_c$ has the measured spin
\[
S_z^{\rm read}=\pm\frac{Mz_c}{\gamma G\tau(T+\tau/2)}=\pm\frac{\mu}{\gamma},
\]
where we substituted $z_c$ from Eq.~\eqref{eq:zeta-quantum}.
So $S_z$ takes only two values: $+\mu/\gamma$ (spin up) with probability $|c_+|^2$, and $-\mu/\gamma$ (spin down) with probability $|c_-|^2$. For the electron $\mu=\gamma\hbar/2$, and these are the familiar values $\pm\hbar/2$. From now on we write $\pm\hbar/2$.

From these probabilities, the average of the $N$-th power of the measured spin is
\begin{equation}\label{eq:SN}
\avg{S_z^N}_{\rm read}=\left(\frac\hbar2\right)^{\!N}|c_+|^2+\left(-\frac\hbar2\right)^{\!N}|c_-|^2 .
\end{equation}
Let $\chi=\begin{pmatrix}c_+\\c_-\end{pmatrix}$. Then Eq.~\eqref{eq:SN} can be written as
\begin{equation}\label{eq:SN-matrix}
\avg{S_z^N}_{\rm read}=\chi^\dagger\begin{pmatrix}(\hbar/2)^N&0\\0&(-\hbar/2)^N\end{pmatrix}\chi=\chi^\dagger\,\hat S_z^N\,\chi ,
\end{equation}
so we can identify the operator that represents this measurement:
\begin{equation}\label{eq:Sz-op}
\hat S_z=\begin{pmatrix}\hbar/2&0\\0&-\hbar/2\end{pmatrix}=\frac\hbar2\,\sigma_z .
\end{equation}
The eigenvalues $\pm\hbar/2$ are the possible results, and the probabilities $|c_\pm|^2$ are the squared moduli of the projections of $\chi$ onto the eigenvectors. Rotating the magnet so that the gradient points along $x$ or $y$ gives, in the same way, $\hat S_x=\frac\hbar2\sigma_x$ and $\hat S_y=\frac\hbar2\sigma_y$.

The eigenstate rule follows at once. From Eq.~\eqref{eq:SN} with $N=1$ and $N=2$, and $|c_+|^2+|c_-|^2=1$, the dispersion of the measured spin is
\[
\avg{S_z^2}_{\rm read}-\avg{S_z}_{\rm read}^2=\frac{\hbar^2}{4}\Big[1-\big(|c_+|^2-|c_-|^2\big)^2\Big]=\hbar^2|c_+|^2|c_-|^2 .
\]
It vanishes if and only if $c_+=0$ or $c_-=0$, that is, if and only if $\chi$ is an eigenvector of $\hat S_z$. For example, for $\chi=\begin{pmatrix}1\\0\end{pmatrix}$ every atom lands in the upper half of the screen, and every run gives $+\hbar/2$. So a state has a definite value of $S_z$ if and only if it is an eigenstate of $\hat S_z$, and the definite value is the eigenvalue.

\subsection{Other spin systems}

The same argument generalizes directly. For a particle whose wave function has more components, the coupling to the field along $z$ has the form $-(B_0+Gz)\hat A_z$, where $\hat A_z$ is a Hermitian ``magnetic-coupling'' matrix. We diagonalize it, $\hat A_zv_j=a_jv_j$. Each eigen-component feels the constant force $F_j=a_jG$ and, by exactly the calculation above, ends up shifted by $z_j=a_j(G/M)\,\tau(T+\tau/2)$, that is, by $z_c$ with $\mu$ replaced by $a_j$. The screen shows one branch for each eigenvalue $a_j$, with weight $|v_j^\dagger\chi|^2$. The measured values are the eigenvalues $a_j$ (up to the factor $1/\gamma$), and the operator of the measurement is $\hat A_z/\gamma$.

\subsection{Orbital angular momentum}\label{sec:orbital}

\subsubsection*{The system and the assumptions}

We now turn to the orbital angular momentum. We consider a neutral atom with one orbiting electron, and we neglect the spin of the electron, so that the wave function has a single component. Let
\begin{itemize}
\item $\mathbf R=(X,Y,Z)$ be the position of the centre of mass of the atom (this is what the detector measures);
\item $\mathbf r=(x,y,z)$ be the position of the electron relative to the centre of mass, with spherical coordinates $(r,\theta,\varphi)$;
\item $M$ be the total mass of the atom, and $m_e$ and $q$ the mass and the charge of the electron.
\end{itemize}
The atom as a whole is neutral, so, as in Sec.~\ref{sec:spin-assump}, the vector potential does not enter the kinetic energy of the centre of mass. The electron, however, is charged, so the vector potential enters its kinetic energy relative to the centre of mass.

\begin{axiom}[Schr\"odinger equation for the atom and Born's rule for position]\label{ax:atom}
The wave function $\Psi(\mathbf R,\mathbf r,t)$ of the atom obeys the Schr\"odinger equation $i\hbar\,\partial_t\Psi=\hat H\Psi$, with
\begin{equation}\label{eq:Hinternal}
\hat H=-\frac{\hbar^2}{2M}\nabla_{\mathbf R}^2+\hat H_{\rm int},\qquad
\hat H_{\rm int}=\frac{1}{2m_e}\left(-i\hbar\nabla-q\mathbf A\right)^2+V(r),
\end{equation}
where $\nabla$ acts on $\mathbf r$ and $V(r)$ is the central potential that binds the electron. The probability density to find the centre of mass at $\mathbf R$ and the electron at $\mathbf r$ relative to it is $|\Psi(\mathbf R,\mathbf r,t)|^2$.
\end{axiom}

\subsubsection*{Classical motion and the operational definition}

As for spin, we first look at the classical picture. A classical electron in orbital motion with angular momentum $\mathbf L$ has the magnetic moment $\boldsymbol\mu=\frac q2\,\mathbf r\times\mathbf v=\frac{q}{2m_e}\mathbf L=\gamma\mathbf L$, with
\begin{equation}\label{eq:gamma-orb}
\gamma=\frac{q}{2m_e}.
\end{equation}
In the Stern--Gerlach field the force on the atom along $z$ is therefore $F_Z=\mu_zG=\gamma L_zG$. Exactly as in Sec.~\ref{sec:SG-classical}, Eq.~\eqref{eq:z-classical} with $\mu_z=\gamma L_z$, the atom reaches the screen at the height
\[
Z=\gamma L_z\,\frac{G}{M}\,\tau\left(T+\frac\tau2\right).
\]
In classical physics $L_z$ may take any value in a continuous range, and so may $Z$. Turning this around, as for spin, an atom detected at height $Z$ has, as read by the apparatus, the magnetic moment $\mu_z^{\rm read}=MZ/[G\tau(T+\tau/2)]$. With the classical relation $\boldsymbol\mu=\gamma\mathbf L$, this motivates:

\begin{axiom}[Operational definition of orbital angular momentum]\label{ax:L}
In the Stern--Gerlach experiment, if the atom is detected at height $Z$, its orbital angular momentum along $z$ is defined as
\begin{equation}\label{eq:Ldef}
L_z^{\rm read}=\frac{\mu_z^{\rm read}}{\gamma}=\frac{MZ}{\gamma G\tau(T+\tau/2)} .
\end{equation}
\end{axiom}

\subsubsection*{The Hamiltonian in the Stern--Gerlach field}

We assume that $\mathbf B$ varies negligibly across the size of the atom, and work in the Coulomb gauge $\nabla\cdot\mathbf A=0$, where $\mathbf A=\frac12\mathbf B\times\mathbf r$. Expanding the square, and using $\nabla\cdot\mathbf A=0$,
\begin{equation}\label{eq:Hint-exp}
\hat H_{\rm int}=\frac{1}{2m_e}\left(-\hbar^2\nabla^2+2i\hbar q\,\mathbf A\cdot\nabla+q^2A^2\right)+V(r)
=\underbrace{\left(-\frac{\hbar^2}{2m_e}\nabla^2+V(r)\right)}_{\hat H_0}+\frac{i\hbar q}{m_e}\mathbf A\cdot\nabla+\frac{q^2A^2}{2m_e}.
\end{equation}
For $\mathbf B$ along $z$, $\mathbf A\cdot\nabla=\frac12(\mathbf B\times\mathbf r)\cdot\nabla=\frac12 B\,(x\partial_y-y\partial_x)=\frac12B\,\partial_\varphi$, and $A^2=\frac14B^2(x^2+y^2)$. With $\gamma=q/2m_e$, the last two terms of Eq.~\eqref{eq:Hint-exp} become $i\gamma\hbar B\,\partial_\varphi+\frac{q^2B^2}{8m_e}(x^2+y^2)$.

We take the same field as before, $\mathbf B=(-GX,0,B_0+GZ)$, with $|GX|\ll|B_0+GZ|$, so that again only the $z$ component matters, $B=B_0+GZ$. We also work in the linear Zeeman regime, in which the quadratic (diamagnetic) term is negligible. Then $\hat H_{\rm int}\simeq\hat H_0+i\gamma\hbar B\,\partial_\varphi$, and the Hamiltonian, keeping the centre-of-mass motion along $Z$ (for the reasons given in Sec.~\ref{sec:spin-assump} and after Eq.~\eqref{eq:Hint-approx}), is
\begin{equation}\label{eq:H-orb}
\hat H=-\frac{\hbar^2}{2M}\partial_Z^2+\hat H_0+i\gamma\hbar\,(B_0+GZ)\,\partial_\varphi .
\end{equation}

\subsubsection*{Solution of the Schr\"odinger equation}

We solve $i\hbar\,\partial_t\Psi=\hat H\Psi$ directly, by separation of variables. We seek solutions of the form
\begin{equation}\label{eq:sep-ansatz}
\Psi(Z,r,\theta,\varphi,t)=\Phi(Z,t)\,a(r,\theta,t)\,P(\varphi).
\end{equation}
The angle $\varphi$ does not appear explicitly in $\hat H$: it enters only through the derivatives $\partial_\varphi$ in the coupling term and $\partial_\varphi^2$ in $\hat H_0$. (In spherical coordinates, $\nabla^2$ contains $\partial_\varphi^2/(r^2\sin^2\theta)$.) When we substitute the product~\eqref{eq:sep-ansatz}, $\varphi$ therefore enters only through $P'/P$ and $P''/P$. The variables separate if these are constants, that is, if $P'=\lambda P$ with a constant $\lambda$. Then $P(\varphi)=e^{\lambda\varphi}$ and $P''=\lambda^2P$. The wave function must be single-valued: the angles $\varphi$ and $\varphi+2\pi$ describe the same point, so $P(\varphi+2\pi)=P(\varphi)$. This requires $e^{2\pi\lambda}=1$, that is,
\[
\lambda=im,\qquad m=0,\pm1,\pm2,\dots
\]
So $P(\varphi)=e^{im\varphi}$ with an \emph{integer} $m$. Since the Schr\"odinger equation is linear, the general solution is a sum of such terms:
\begin{equation}\label{eq:sum-m}
\Psi(Z,r,\theta,\varphi,t)=\sum_{m}\Phi_m(Z,t)\,a_m(r,\theta,t)\,e^{im\varphi}.
\end{equation}

We substitute one term of this sum into the Schr\"odinger equation. On it, $\partial_\varphi$ acts as multiplication by $im$, so the coupling term becomes $-\gamma\hbar m(B_0+GZ)$, and $\hat H_0$ becomes an operator $\hat H_0^{(m)}$ that acts on $r$ and $\theta$ only (with $\partial_\varphi^2$ replaced by $-m^2$). The equation separates into one equation for the internal motion and one for the centre of mass:
\begin{align}
i\hbar\,\partial_ta_m&=\hat H_0^{(m)}a_m ,\label{eq:am-eq}\\
i\hbar\,\partial_t\Phi_m&=\left[-\frac{\hbar^2}{2M}\partial_Z^2-\gamma\hbar mB_0-\gamma\hbar mGZ\right]\Phi_m .\label{eq:Phim}
\end{align}
Indeed, if $a_m$ and $\Phi_m$ obey these two equations, the product $\Phi_ma_me^{im\varphi}$ obeys the full Schr\"odinger equation.

\emph{The initial state.} We take an initial state in which the centre of mass and the internal motion are uncorrelated, $\Psi_0=\Phi_0(Z)\,\psi_0(r,\theta,\varphi)$. Since $\psi_0$ is single-valued, it has a Fourier series in $\varphi$ with integer $m$,
\begin{equation}\label{eq:fourier-phi}
\psi_0(r,\theta,\varphi)=\sum_m a_m(r,\theta,0)\,e^{im\varphi}.
\end{equation}
Here the coefficients $a_m(r,\theta,0)$ are the initial values of the functions $a_m(r,\theta,t)$ in Eq.~\eqref{eq:sum-m}, and $\Phi_m(Z,0)=\Phi_0(Z)$. We define
\begin{equation}\label{eq:Pm}
P_m=2\pi\int_0^\infty r^2\,\dd r\int_0^\pi\sin\theta\,\dd\theta\,|a_m(r,\theta,t)|^2 .
\end{equation}
The operator $\hat H_0^{(m)}$ is Hermitian, so by Eq.~\eqref{eq:am-eq} the integral in Eq.~\eqref{eq:Pm} does not change in time: $P_m$ is the same at all times. The factor $2\pi$ comes from the integral over $\varphi$: since $\int_0^{2\pi}e^{i(m-n)\varphi}\,\dd\varphi=2\pi\,\delta_{mn}$, the normalization of $\psi_0$, at $t=0$, gives $\sum_mP_m=1$. We will show that $P_m$ is the probability of the value $\hbar m$.

\emph{The centre of mass.} Equation~\eqref{eq:Phim} has exactly the same form as the spin equation~\eqref{eq:eta-eq}, with $\mu$ replaced by $\gamma\hbar m$, that is, with the constant force
\begin{equation}\label{eq:Fm}
F_m=\gamma\hbar mG .
\end{equation}
We can therefore use the solution of Sec.~\ref{sec:SG-solution}. The result is
\begin{equation}\label{eq:Phim-final}
\Phi_m(Z,\tau+T)=e^{i\Theta_m(Z)}\,\Phi_{\rm free}(Z-d_m,\tau+T),
\qquad
d_m=\frac{F_m}{M}\tau\left(T+\frac\tau2\right)=\gamma\hbar m\,\frac{G}{M}\,\tau\left(T+\frac\tau2\right),
\end{equation}
\begin{equation}\label{eq:Thetam}
\Theta_m(Z)=\frac1\hbar\left[F_m\tau Z-\frac{F_m^2\tau^3}{6M}-\frac{F_m^2\tau^2T}{2M}+\gamma\hbar mB_0\tau\right],
\end{equation}
where $\Phi_{\rm free}$ is the free evolution of $\Phi_0$. So $|\Phi_m(Z,\tau+T)|^2=|\Phi_{\rm free}(Z-d_m,\tau+T)|^2$. By the definition~\eqref{eq:Ldef}, an atom found at $Z=d_m$ has the measured value $L_z^{\rm read}=\hbar m$.

\subsubsection*{The probabilities and the operator}

\begin{figure}[t]
\centering
\begin{tikzpicture}
\begin{axis}[
  width=0.8\textwidth, height=4.6cm,
  xlabel={$Z$}, ylabel={$\rho(Z)$},
  xmin=-3.2, xmax=3.2, ymin=0, ymax=0.75,
  xtick={-2,-1,0,1,2},
  xticklabels={$d_{-2}$,$d_{-1}$,$0$,$d_1$,$d_2$},
  ytick=\empty, axis lines=left,
  every axis plot/.append style={thick,samples=500}
]
\addplot[blue!70!black,domain=-3.2:3.2]
 {0.10*exp(-(x+2)^2/0.02)+0.20*exp(-(x+1)^2/0.02)+0.35*exp(-(x)^2/0.02)+0.25*exp(-(x-1)^2/0.02)+0.10*exp(-(x-2)^2/0.02)};
\node[font=\scriptsize,blue!70!black] at (axis cs:-2,0.18) {$P_{-2}$};
\node[font=\scriptsize,blue!70!black] at (axis cs:-1,0.28) {$P_{-1}$};
\node[font=\scriptsize,blue!70!black] at (axis cs:0,0.43) {$P_{0}$};
\node[font=\scriptsize,blue!70!black] at (axis cs:1,0.33) {$P_{1}$};
\node[font=\scriptsize,blue!70!black] at (axis cs:2,0.18) {$P_{2}$};
\end{axis}
\end{tikzpicture}
\caption{Density of the centre of mass on the screen in the orbital Stern--Gerlach experiment, Eq.~\eqref{eq:rhoZ2}. There is one peak for each integer $m$, at $Z=d_m$, with weight $P_m$. (The weights shown are only illustrative.)}
\label{fig:Lz}
\end{figure}
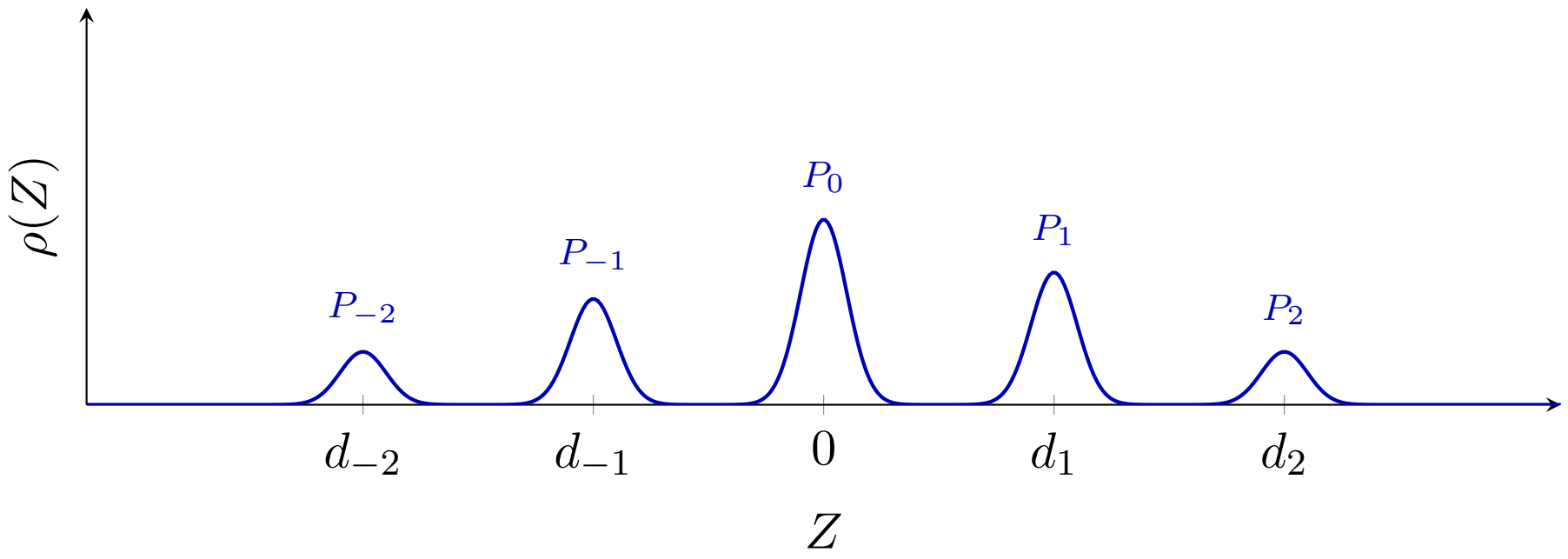

We again define $\rho_0(Z)=|\Phi_{\rm free}(Z,\tau+T)|^2$. By Born's rule for position, the density of the centre of mass on the screen is obtained by integrating over the internal coordinates:
\begin{equation}\label{eq:rhoZ1}
\rho(Z)=\int \dd^3r\,|\Psi(Z,\mathbf r,\tau+T)|^2,
\qquad
\Psi=\sum_m e^{i\Theta_m}\Phi_{\rm free}(Z-d_m,\tau+T)\,a_m(r,\theta,\tau+T)\,e^{im\varphi} .
\end{equation}
The squared modulus contains a double sum over $m$ and $n$. The integration over $\varphi$ removes the cross terms, since $\int_0^{2\pi}e^{i(m-n)\varphi}\,\dd\varphi=2\pi\,\delta_{mn}$, and the remaining integral over $r$ and $\theta$, together with the factor $2\pi$, gives $P_m$. Hence
\begin{equation}\label{eq:rhoZ2}
\rho(Z)=\sum_mP_m\,\rho_0(Z-d_m).
\end{equation}
If the packet width is small compared with the spacing $d_{m+1}-d_m$, the peaks do not overlap. Let $I_m$ be the interval around $d_m$ that extends halfway to the neighbouring peaks. The probability to find the atom in $I_m$ is
\begin{equation}\label{eq:rhoL}
\int_{I_m}\rho(Z)\,\dd Z=\sum_nP_n\int_{I_m}\rho_0(Z-d_n)\,\dd Z\simeq P_m ,
\end{equation}
since only the peak $n=m$ lies inside $I_m$, and $\int\rho_0\,\dd Z=1$. An atom found in $I_m$, near $Z=d_m$, has the measured value $L_z^{\rm read}=\hbar m$. So $L_z$ takes the discrete values $\hbar m$, $m\in\mathbb Z$, with probabilities $P_m$ (Fig.~\ref{fig:Lz}), instead of the continuous range of classical physics. The integer values come directly from the single-valuedness of the wave function.

Finally we derive the operator. From these probabilities,
\begin{equation}\label{eq:LN1}
\avg{L_z^N}_{\rm op}=\sum_m(\hbar m)^NP_m .
\end{equation}
On the other hand, from the Fourier expansion~\eqref{eq:fourier-phi},
\[
\left(-i\hbar\,\partial_\varphi\right)^N\psi_0=\sum_m(\hbar m)^N\,a_m(r,\theta,0)\,e^{im\varphi},
\]
and therefore, using again $\int_0^{2\pi}e^{i(m-n)\varphi}\,\dd\varphi=2\pi\,\delta_{mn}$ and the definition~\eqref{eq:Pm} of $P_m$,
\begin{equation}\label{eq:LN2}
\int \dd^3r\,\psi_0^*\left(-i\hbar\,\partial_\varphi\right)^N\psi_0=\sum_m(\hbar m)^NP_m=\avg{L_z^N}_{\rm op}.
\end{equation}
We can clearly see that the operator for $L_z^N$ is $(-i\hbar\,\partial_\varphi)^N$, that is,
\begin{equation}\label{eq:Lz-op}
\hat L_z=-i\hbar\,\frac{\partial}{\partial\varphi}=-i\hbar\left(x\frac{\partial}{\partial y}-y\frac{\partial}{\partial x}\right).
\end{equation}
Rotating the apparatus gives the other components, and altogether
\begin{equation}\label{eq:L-op}
\hat{\mathbf L}=-i\hbar\,\mathbf r\times\nabla .
\end{equation}
From these we can construct $\hat{\mathbf L}^2=\hat L_x^2+\hat L_y^2+\hat L_z^2$. This operator can also be obtained from a separate Gedanken experiment, which we leave for future work.

\section{Discussion}\label{sec:discussion}

\paragraph{What has been achieved.}
We have succeeded in reducing the measurements of all the familiar observables of non-relativistic quantum mechanics, namely momentum, energy, spin and orbital angular momentum, to measurements of position. In every one of our Gedanken experiments the only thing that is read is where the particle is found (together with the time shown by a clock):
\begin{itemize}
\item for \emph{momentum}, the place $x$ where a freely flying particle hits a distant screen at the time $t$ (Sec.~\ref{sec:momentum});
\item for \emph{energy in the continuous spectrum}, the place where the escaping particle is found after a long time (Sec.~\ref{sec:energy-scatt});
\item for \emph{energy in the discrete spectrum}, the same reading, after the levels have been released slowly one by one in the ATOF experiment (Sec.~\ref{sec:energy-bound});
\item for \emph{spin} and \emph{orbital angular momentum}, the height at which the particle or atom hits the screen behind a Stern--Gerlach magnet (Sec.~\ref{sec:spin}).
\end{itemize}
From these readings, and from nothing else but the Schr\"odinger equation and Born's rule for position, we have derived the standard rules: the operators $-i\hbar\nabla$, $\hat H$, $\tfrac{\hbar}{2}\boldsymbol\sigma$ and $-i\hbar\,\mathbf r\times\nabla$; their eigenvalues as the possible results; the eigenstates as the states with a definite value; and the squared moduli of the expansion coefficients as the probabilities. Besides the operational definitions themselves, only one further axiom was needed, the adiabatic one (Axiom~\ref{ax:adiab}), and it too is motivated by classical physics. No interpretation-specific assumption was used: the derivations hold in standard quantum mechanics as it is usually taught. In this sense Bell's remark that all measurements are, in the end, position measurements is not only stated here, but carried out.

\paragraph{Operational definitions behind the postulates.}
In the usual axiomatic presentation, the operators and the probability rules are postulated. Our derivations suggest that behind these postulates stand operational definitions of the observables, like ours or some others. This fits well with the historical roots of the Copenhagen interpretation, which was shaped by the positivist idea that the meaning of a physical quantity is given by the procedure used to measure it. Today most philosophers of science regard operational definitions as useful and important, but not as the whole story about what a physical quantity is. We share this view. For us the operational definitions are a tool. They make the postulates intuitive and natural for students, and they show clearly what a ``measurement'' of a given quantity actually involves.

\paragraph{Measurement as experiment.}
In each of our Gedanken experiments the system interacts strongly with the apparatus. The potential is switched off, or slowly deformed, or a magnetic field gradient pulls the branches apart. The initial state is changed by this interaction, sometimes very much. The result of the ``measurement'' is therefore not, in general, a value that the system had before. It is the \emph{operational} value of the quantity, produced by the whole experiment. For this reason the word \emph{experiment} may be more fitting than \emph{measurement}, as Bell himself suggested~\cite{Bell}.

A simple example makes this concrete. Consider a particle in a real bound state, for instance the ground state of a potential well. In Bohmian mechanics~\cite{Bohm,DGZ}, where the particle has a definite position and velocity at all times, the velocity of the particle in such a state is zero: the particle is at rest. Yet the TOF experiment of Sec.~\ref{sec:momentum} gives a broad distribution of momenta, $|\varphi_0(p_x)|^2$. There is no contradiction. When the potential is switched off, the wave function spreads, and the particle is set in motion by it. The TOF experiment does not reveal the velocity the particle had before; it produces an asymptotic velocity through the free evolution.

\paragraph{Contextuality and the Kochen--Specker theorem.}
The Kochen--Specker theorem~\cite{KochenSpecker,Mermin} shows that, for a Hilbert space of dimension three or more, one cannot assign to all observables pre-existing values in a way that does not depend on which other compatible observables are measured together with them. A hidden-variable theory such as Bohmian mechanics must therefore be \emph{contextual}: the result of measuring an observable may depend on the experimental arrangement.

Seen from the operational point of view of this paper, this requirement is natural and even expected. Different Gedanken experiments that are said to measure ``the same observable'' are, physically, different experiments. In Sec.~\ref{sec:energy} we saw two different procedures for energy: a TOF experiment for the continuous spectrum, and an adiabatic TOF experiment for the discrete spectrum. The Remark at the end of Sec.~\ref{sec:energy-bound} gives yet another one, and one can imagine many more. They all reproduce the same statistics, because they all lead to the same operator $\hat H$. But nothing requires them to give the same result for a single run, since they act differently on the system. Contextuality is thus a rather natural requirement. In our view it does not show that reality itself depends on the context. It shows rather that a measurement is a complicated procedure that changes the initial state, and that its result belongs to the system \emph{together with} the apparatus.

\paragraph{Other scenarios.}
Finally, our TOF and Stern--Gerlach experiments are only one possible way to define the observables and to derive the standard postulates. Following the same method, one can easily imagine other scenarios, \emph{pro suo ingenio}.

\section*{Acknowledgment}
This research did not receive any specific grant from funding agencies in the public, commercial, or not-for-profit sectors.

\section*{Data availability statement}
The authors confirm that the data supporting the findings of this study are available within the article.

\end{document}